\documentclass[acmsmall,nonacm]{acmart}

\usepackage{amsmath}
\usepackage{graphicx}
\usepackage{subcaption}
\usepackage{wrapfig}
\usepackage{booktabs,tabularx,multirow}
\usepackage{pifont}
\usepackage[table]{xcolor}
\usepackage{xspace}
\usepackage{enumitem}
\usepackage[most]{tcolorbox}
\usepackage{placeins}
\usepackage{flafter}
\usepackage{needspace}
\usepackage{eso-pic}

\newcommand{\bgal}{Bgal\xspace}
\newcommand{\mgal}{Mgal\xspace}
\newcommand{\twh}{TWh\xspace}
\begin{document}
\title[Every Liter Has a ZIP Code]{%
Every Liter Has a ZIP Code: A Spatiotemporal Assessment of U.S.\ Data Center
Water Consumption Across Subwatersheds}

\definecolor{rank0}{HTML}{DCEFE0}\definecolor{rank1}{HTML}{DCEAF4}\definecolor{rank2}{HTML}{F8EFCD}%
\definecolor{rank3}{HTML}{F6DFC5}\definecolor{rank4}{HTML}{F5D8D4}%

\author{Yuelin Han}
\affiliation{%
  \institution{University of California, Riverside}
 \country{USA}
}

\author{Zhifeng Wu}
\affiliation{%
  \institution{University of California, Riverside}
 \country{USA}
}

\author{Adam Wierman}
\affiliation{%
  \institution{California Institute of Technology}
 \country{USA}
}
\email{adamw@caltech.edu}

\author{Shaolei Ren}
\affiliation{%
  \institution{University of California, Riverside}
 \country{USA}
}
\email{shaolei@ucr.edu}

\begin{abstract}
The rapid growth of AI has increased data center water consumption, both onsite for cooling and offsite at the power plants that generate data center electricity. Existing  estimates of data center water consumption are typically national or regional annual totals, yet water is a local and seasonal resource with limited fungibility: it flows in one direction through a network of subwatersheds. In this paper, we trace the onsite and offsite water consumption of 1,451 data centers in the contiguous U.S.\ to their source subwatersheds month by month, identified by 12-digit hydrologic unit codes (HUC12s), and follow the resulting streamflow reduction downstream through the U.S.\ Geological Survey (USGS) surface water network.
We estimate that these data centers consumed 37.94 billion gallons (Bgal) of water in 2024, including 15.17~Bgal onsite and 22.77~Bgal offsite (excluding evaporation from hydropower reservoirs).
Their fresh water is highly concentrated, drawn from just 857 of the 86,733 HUC12 subwatersheds, and 55 of them supply half of it. Importantly, water does not follow electricity or carbon: the 100 power plants that consume the most water for data centers account for 72.6\% of the offsite water but only 26.5\% of the data center electricity and 40.0\% of the associated CO$_2$ emissions. Moreover, data center water consumption peaks in July and August, at about 35\% above the monthly average, and its surface water consumption
can reduce streamflow to varying degrees
across 3,849 downstream subwatersheds, home to 42.2 million residents. Under the streamflow of the August 2011 drought, the reduction due to upstream data center water consumption would reach at least 10\% in 21 of these subwatersheds. Finally, we recommend subwatershed-level and monthly water reporting, downstream impact assessment for data center siting and electricity sourcing, and place- and time-matched water-positive commitments.
\end{abstract}

\maketitle
\section{Introduction}\label{sec:intro}

Generative artificial intelligence (AI) has the potential to accelerate scientific discovery and broaden access to specialized knowledge. As developers train larger models and more people use AI services, demand for computing has grown rapidly. This growth, in turn, has increased the electricity needed to power data center servers and the systems that cool them. For example, in the U.S., data centers accounted for approximately 4.4\% of total electricity consumption in 2023, and their share is projected to reach 6.7--12.0\% by 2028~\cite{shehabi2024us}.

Cooling can account for a substantial share of a data center's site-level power demand, particularly in summer, when high outdoor temperatures reduce the temperature difference available for heat rejection and limit opportunities for economizer (``free'') cooling. Under these conditions, reliance on mechanical refrigeration can substantially increase the power required for cooling. For example, a highly efficient data center may achieve an annual power usage effectiveness (PUE, the ratio of total facility energy to IT equipment energy) as low as 1.1, yet its hourly PUE can reach 1.4 or higher under peak summer conditions \cite{Google_Water_Energy_Tradeoff_Response_to_EU_2026_EuropeanCommission_DataCentreEnergyEfficiencyRating_2026,Shaolei_Water_BatteryCoDesign_eEnergy26_poster_10.1145/3765611.3815390}. With a fixed site power limit, this PUE increase leaves substantially less power available for computing.

Evaporative cooling, including adiabatic precooling of outdoor air, can reduce reliance on mechanical refrigeration by cooling air toward its wet-bulb temperature, which extends the hours available for economizer cooling and lowers chiller load.
Depending on the cooling system and local climate, this approach can lower peak site power demand by 10--30\% relative to dry cooling and keep summer PUE close to its annual value~\cite{Shaolei_Water_BatteryCoDesign_eEnergy26_poster_10.1145/3765611.3815390,Google_Water_10percent_Less_Energy_CliamteCounscious_Blog,Google_Water_Energy_Tradeoff_Response_to_EU_2026_EuropeanCommission_DataCentreEnergyEfficiencyRating_2026,DataCenter_PeakPower_Water_Tradeoff_AdvancesAppliedEnergy_2026_VANZETTEN2026100269,Water_Amazon_Cooling_3point3Percent_Weissman_Closed_Loop_Cooling_2026}.
However, these power savings come with a tradeoff: water evaporates as the system rejects heat, and the resulting onsite water consumption can be substantial.
For example, one technology company reported that its global water consumption (i.e., the evaporated portion of water withdrawal) rose by more than 30\% from 2024 to 2025, reaching 10.9 billion gallons~\cite{Google_SustainabilityReport_2026}.

Beyond the water consumed onsite for cooling, data centers also account for offsite water consumption through their electricity use. At thermoelectric plants that use evaporative cooling, a portion of the cooling water evaporates as the plant rejects waste heat~\cite{macknick2012operational,Shaolei_Water_AI_Thirsty_CACM}. As these plants are sometimes far from the data centers they serve, a data center can contribute to offsite water consumption in watersheds far from its own.

In light of mounting global water challenges~\cite{Water_Bankruptcy_GlobalWaterBankruptcy_UnitedNationsUniversity_2026}, it has become increasingly important to measure and mitigate data center water consumption.
Existing studies typically estimate this consumption at national or regional scales~\cite{shehabi2024us,siddik2021environmental,masanet2026estimating,Shaolei_Water_AI_Thirsty_CACM,Water_Geography_Harvard_FrancescaDominici_arXiv_2026_guidi2026hidden}, which are valuable for gauging the overall magnitude but do not show where within a country or region the water is drawn or where it reduces streamflow.
For example, a recent Lawrence Berkeley National Laboratory (LBNL) report estimates that U.S.\ data centers consumed approximately 17 billion gallons of water onsite in 2023, and that the offsite water consumption associated with their electricity use, including hydropower, exceeded 200 billion gallons~\cite{shehabi2024us}.

Whether the national or aggregate numbers are large is itself often debated and depends on the comparison. The estimated 17 billion gallons of onsite water consumption in 2023, drawn primarily from public water systems~\cite{han2026smallbottle}, is more than 1\% of the water consumed by public supply systems in the contiguous U.S.~\cite{Water_US_Public_WaterAnalysis_USGS_Report_2025_Medalie2025} and exceeds the estimated public supply water consumption of Connecticut, a state of 3.6 million people (Appendix~\ref{app:lbnl_share}).
On the other hand, relative to the total water consumption for crop irrigation, public supply, and electricity generation (including evaporation from hydropower reservoirs) in the contiguous U.S., the combined onsite and offsite water consumption of U.S.\ data centers estimated by LBNL~\cite{shehabi2024us} is about 0.7\% (Appendix~\ref{app:lbnl_share}).
Either way, these national comparisons cannot show where or when data centers consume water, obscuring a fundamental point: water is inherently \emph{local} and \emph{seasonal}.

Water is drawn from specific rivers, aquifers, and public water systems, whose treatment and distribution capacity, like that of the power grid, is sized for local peak demand rather than national annual totals~\cite{han2026smallbottle}. A single large data center campus can account for a substantial share of a local utility's capacity, especially in summer, when its cooling demand peaks along with residential and agricultural use~\cite{han2026smallbottle}.
Such capacity constraints have already shaped local decisions.
In the UK, Thames Water has reportedly considered restricting the water use of data centers or charging them more at peak times~\cite{AI_Water_Land_Impact_LincolnInsitute_ThamesWater_UK_Restrict_DataCenter_Policy_2025,bloomberg2023thames}, and in Iowa, the West Des Moines water utility said in 2022 that it would consider future data center projects only if the operator could significantly reduce peak water use~\cite{AI_Water_ChatGPT_Iowa_PeakDemand_News_AP_2023}. In Indiana, a hyperscale data center campus under construction will not receive its full peak water allocation of 8 million gallons per day until 2031 under its water service agreement~\cite{Water_Lebanon_LEAP_DataCenter_Meta_Final_2025,han2026smallbottle}.

Moreover,
water availability varies seasonally, typically with the timing of precipitation and snowmelt, and can be out of phase with demand. This mismatch is further compounded by the high consumptive ratio of data centers: data centers often consume 70--90\% of the water they withdraw, compared with roughly 12\% for public supply in the U.S.\ as a whole~\cite{han2026smallbottle, Water_US_Public_WaterAnalysis_USGS_Report_2025_Medalie2025}, so their withdrawals return little water to local streams and can reduce water availability downstream. For example, one data center campus in The Dalles, Oregon, consumed 361.4 million gallons of water onsite in 2024~\cite{Google_SustainabilityReport_2025}, about 3.3 times the estimated 108 million gallons consumed by all other customers of the city's water utility combined, based on their metered deliveries and the national average consumptive ratio of public supply~\cite{Water_TheDalles_Google_Water_2026,Water_US_Public_WaterAnalysis_USGS_Report_2025_Medalie2025}. Concerns over such large local water consumption have begun to affect data center projects. In Belgium, the regional government recently revoked a permit amendment that would have cooled a data center with water drawn from a nearby river, citing its water demand and drought risk, and later ordered construction at the site to stop~\cite{Water_Google_PauseBelgium_Virginia_Downstream_Concern_FortuneNews_2026_lutz2026google}.

Local water resources collectively form a directed network shaped by terrain rather than by power lines or jurisdictional boundaries. The U.S. Geological Survey (USGS) divides the contiguous U.S. into nearly 87,000 subwatersheds, each identified by a 12-digit hydrologic unit code (HUC12) and linked to the subwatershed immediately downstream, forming a tree-like network that traces the main paths of surface water flow downstream from headwaters~\cite{USGS_Water_HydrologicUnitCode_usgsHydrologicUnits,usgs_wbd}. Without engineered transfers such as pipelines or canals, water consumed in one subwatershed can reduce the flow in every subwatershed downstream of it, whereas water conserved in one subwatershed does little to relieve depletion in another that lies upstream or on a separate flow path (Figure~\ref{fig:concept_a}). Importantly, spatial proximity does not imply hydraulic connection:
in nearly 60\% of adjacent HUC12 pairs, neither subwatershed lies downstream of the other (Section~\ref{sec:bg_huc}). In this respect, water differs fundamentally from electricity: surface water flows in one direction through a network whose topology is set by terrain, whereas electricity is largely interchangeable within a large power region, subject to transmission capacity.

\textbf{Contributions.} Given the limited fungibility of water across subwatersheds and months, we seek to answer three questions: (1) \emph{where is water consumed to support data center operations}, (2) \emph{which downstream subwatersheds are affected by that consumption}, and (3) \emph{how does the impact vary from place to place and from month to month?} To answer them, we compile 1,451 data centers\footnote{Throughout this paper, a data center refers to an individual data center building or facility as recorded in the Aterio dataset~\cite{aterio_datacenters}. A data center campus may comprise multiple such facilities of the same operator.} in the contiguous U.S. that were operational as of January 1, 2024~\cite{aterio_datacenters}. We trace both the onsite and offsite water consumption of each data center to its source HUC12 subwatersheds, the spatial units widely used for water-resource planning, management, and conservation by agencies at the federal~\cite{Water_HUC12_USGS_NationalIntegratedWaterAvailabilityAssessment_NWAA_2025,Water_US_Public_WaterAnalysis_USGS_Report_2025_Medalie2025,Water_HUC12_EPA_HealthyWatershedsAssessments_PHWA_2025,Water_HUC12_USDA_NRCS_NWQI_Webpage_2025,Water_HUC12_USForestSurvice_WatershedConditionFramework_2022}, state~\cite{Water_HUC12_Planning_California_NPS_2024}, and county~\cite{Water_HUC12_IowaCounty_LWRM_2025} levels, as well as in private-sector water stewardship~\cite{Water_HUC12_Alliance_Water_Stewardship_Ecolab_Garyville_2025}. We then follow the resulting streamflow reduction down the U.S.\ surface water network, month by month, comparing the data center water consumption of 2024 with historical streamflow (Section~\ref{sec:methodology}).

Nationally, we estimate that these data centers used 128.1~TWh of electricity in 2024, about 3\% of U.S.\ net electricity generation and 0.6\% of U.S.\ end-use energy consumption~\cite{eia_electricity_profile_2024,EIA_MonthlyEnergyReview_2026_11}.
This electricity use is associated with 39.6~Mt of location-based Scope~2 CO$_2$ emissions, about 2.7\% and 0.6\% of gross U.S.\ power-sector and  all-sector greenhouse gas emissions in 2024, respectively~\cite{umd2026ghgia}.
The data centers also consumed 37.94 billion gallons (Bgal) of water, including 15.17~Bgal onsite and 22.77~Bgal offsite at the thermal power plants that supply them (Section~\ref{sec:results_overview}).
Out of the 37.94~Bgal,
 the fresh water consumption for data centers is 34.51~Bgal or about 0.1\% of U.S.\ freshwater consumption across crop irrigation, public supply, and thermoelectric power, while counting evaporation from hydropower reservoirs for both the data centers and the U.S.\ total raises this share to about 0.5\% (Appendix~\ref{app:hydro_share}).
The onsite fresh water of the data centers in our sample is about 1\% of U.S.\ public-supply water consumption (based on the most recent USGS assessment for water years 2010--2020~\cite{Water_US_Public_WaterAnalysis_USGS_Report_2025_Medalie2025}), and their offsite fresh water is about 2.5\% of the fresh water consumed by thermoelectric plants in 2024, as reported to EIA~\cite{eia_thermoelectric_cooling_water}.

These national shares are meant to convey the scale of our sample. The 1,451 data centers include most of the largest in the U.S. (as of January 1, 2024), and their 128.1~TWh of electricity is about three-quarters of LBNL's estimate for all U.S.\ data centers in 2023~\cite{shehabi2024us}. Collectively, they account for less than 1\% of U.S.\ water consumption with or without hydropower (0.49\% and 0.12\%, respectively), as they do for U.S.\ end-use energy consumption (0.58\%) and gross greenhouse gas emissions (0.64\%). Yet water is consumed locally, and our analysis reveals subwatershed-level patterns that national totals obscure.

In our analysis, offsite water counts only the cooling water consumed at thermoelectric plants that report it to EIA~\cite{eia923}, and excludes evaporation from hydropower reservoirs unless otherwise noted.
We first find that water does not follow electricity or carbon: the 100 power plants that consume the most water for data centers account for 72.6\% of the offsite water but only 26.5\% of the data center electricity and 40.0\% of the associated CO$_2$, and nuclear plants, which emit no CO$_2$, consume a third of the offsite water.

Spatially, the fresh water is drawn from only 857 of the 86,733 HUC12 subwatersheds, and just 55 of them (6.4\%) supply half of it (Section~\ref{sec:results_spatial}). Different metrics point to different places: the largest sources by volume are concentrated in Virginia and the Carolinas, the largest by stress-weighted consumption lie mostly in the arid West, led by Arizona, and data centers account for at least 10\% of local water consumption in 106 source subwatersheds, mainly in data center hubs. Temporally, data center water consumption peaks in July and August at about 35\% above the monthly average across sources, and at a tenth of the sources, the peak month exceeds three times the average month, a variation that annual figures cannot capture (Section~\ref{sec:results_temporal}).

\begin{wrapfigure}{R}{0.36\linewidth}
\vspace{-4pt}
\centering
\includegraphics[width=\linewidth]{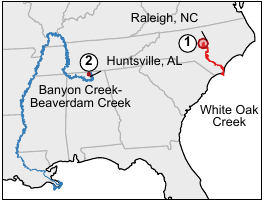}
\vspace{-16pt}
\caption{Two sources of data center water (circles) and the subwatersheds below them on their way to the Atlantic Ocean and the Gulf of Mexico: (1) offsite water at White Oak Creek, North Carolina (red), and (2) onsite water at Banyon Creek-Beaverdam Creek, Alabama (blue). }
\label{fig:intro_flowpaths}
\vspace{-10pt}
\end{wrapfigure}
Through the water network, the surface water consumed at 762 sources impacts the streamflow of 3,849 downstream subwatersheds, home to 42.2 million residents (Section~\ref{sec:results_downstream}). The impact depends on each source and on hydrological conditions. For example, data centers consume 564~Mgal of cooling water at White Oak Creek, North Carolina, and 40~Mgal onsite at Banyon Creek-Beaverdam Creek, Alabama (Figure~\ref{fig:intro_flowpaths}). With the modeled streamflow of August 2011, the streamflow reduction reaches 40.4\% just below White Oak Creek and 2.4\% just below Banyon Creek-Beaverdam Creek following the USGS convention of assigning public-supply consumption \cite{usgs_ps_reanalysis}.
Across all source subwatersheds for data center water consumption, the streamflow of that drought month would push the streamflow reduction to at least 10\% in 21 downstream subwatersheds, home to about 192,000 residents, compared with only two under a typical August built from the 11-year mean streamflow between 2010 and 2020.

Taken together, our results show that the water consumption of data centers is concentrated in a small number of subwatersheds, peaks in the hottest months, reaches communities far downstream, and does not follow electricity or carbon, with impacts that differ from source to source.
In other words, every liter of data center water has a Zone Improvement Plan (ZIP) Code, and assessing its impact requires knowing where and when it is consumed and where it flows.

Based on these findings, we recommend that data center water consumption be reported by source subwatershed and by month, covering both onsite and offsite water; that siting and electricity sourcing decisions assess the water stress of source subwatersheds and the communities downstream; and that water-positive commitments be matched to the places and months of consumption (Section~\ref{sec:recommendations}). Although our analysis is a first-order assessment constrained by public data (Section~\ref{sec:conclusion}), it provides a framework for evaluating data center water consumption at the appropriate scale at which water is planned and managed \cite{Water_HUC12_USGS_NationalIntegratedWaterAvailabilityAssessment_NWAA_2025,Water_US_Public_WaterAnalysis_USGS_Report_2025_Medalie2025,Water_HUC12_EPA_HealthyWatershedsAssessments_PHWA_2025,Water_HUC12_USDA_NRCS_NWQI_Webpage_2025,Water_HUC12_USForestSurvice_WatershedConditionFramework_2022,Water_HUC12_Planning_California_NPS_2024,Water_HUC12_IowaCounty_LWRM_2025}.

\section{Background}\label{sec:background}

In this section, we provide background on data center water consumption and describe the U.S.\ water network represented by USGS HUC12 subwatersheds.

\subsection{Data Center Water Consumption}\label{sec:bg_water}

Data centers consume water both onsite and offsite, sometimes referred to as Scope~1 and Scope~2 water consumption, respectively, by analogy with the emission scopes used in carbon accounting~\cite{Water_Electricity_EWIF_Water_Intensity_WorkingPaper_WorldResourcesInstitute_2020_reig2020guidance,Shaolei_Water_AI_Thirsty_CACM}.
Here, water consumption refers to the portion of water withdrawn that is not returned to its source, primarily through evaporation in the cooling systems of data centers and thermoelectric power plants.
Consumed water is lost to the local water system and thus can reduce water availability downstream. Unless otherwise stated, we study water consumption throughout this paper.

\subsubsection{Scope 1: Onsite water.} Many data centers consume water to remove the heat generated by their servers. Although closed-loop liquid cooling is increasingly common for moving heat away from high-density AI servers, this heat must ultimately be rejected to the outdoor environment. Evaporative cooling, whether in cooling towers or evaporatively assisted air handlers, rejects heat by evaporating water, whereas dry cooling uses little water but more electricity, especially on hot days when mechanical refrigeration is needed~\cite{han2026smallbottle}. Some dry cooling systems also use adiabatic assistance, which precools incoming air by water evaporation, typically only on the hottest days.

Many data centers buy treated water from the local public water system, which draws it from rivers, reservoirs, or wells~\cite{han2026smallbottle}. Thus, although this water is consumed onsite, it is withdrawn at the utility's sources, which may lie in a different subwatershed from the data center. Onsite water consumption also rises in hot months, when evaporative cooling is used most.

Depending on water quality, data centers typically consume 70--90\% of the water they withdraw, compared with roughly 12\% for public supply water use as a whole in the U.S.~\cite{han2026smallbottle,Water_US_Public_WaterAnalysis_USGS_Report_2025_Medalie2025}. As a result, a data center using evaporative cooling can account for a much larger share of local water consumption than its share of withdrawals would suggest, particularly in subwatersheds where public supply is the dominant water use.

\subsubsection{Scope 2: Offsite water.} Generating the electricity that data centers use also consumes water at power plants. Thermoelectric plants use cooling water to condense the steam that drives their turbines. A recirculating system with a wet cooling tower evaporates part of its cooling water and withdraws makeup water to replace the loss, whereas a once-through system withdraws large volumes and returns most of them, warmer, consuming relatively little~\cite{macknick2012operational}. Wind, solar photovoltaic, and simple-cycle gas turbines require almost no cooling water, so the water consumed per kilowatt-hour depends on the mix of plants that generate the electricity and their cooling technologies. The U.S.\ Energy Information Administration (EIA) collects monthly cooling water withdrawal and consumption data from thermoelectric plants, mainly those with at least 100~MW of steam-electric capacity, nuclear plants included~\cite{eia_thermoelectric_cooling_water,eia923,eia860}.

\subsection{U.S. Water Network}\label{sec:bg_huc}

Surface water is organized by drainage areas: land areas, bounded by ridgelines (drainage divides), within which all surface water flows toward a common outlet. The USGS Watershed Boundary Dataset (WBD) delineates these areas as hydrologic units nested in six levels (regions, subregions, basins, subbasins, watersheds, and subwatersheds), identified by HUCs of 2, 4, 6, 8, 10, and 12 digits, respectively~\cite{usgs_wbd}. Each level appends two digits to the code of the unit that contains it, so a HUC12 code also identifies the watershed (HUC10), subbasin (HUC8), and larger units to which the subwatershed belongs. In the contiguous U.S., the hierarchy ranges from 18 regions (HUC2) through 2,179 subbasins (HUC8), averaging about 4,100~km$^2$, down to 86,733 subwatersheds (HUC12), averaging about 100~km$^2$, in the October 2020 version of the dataset~\cite{usgs_wbd,usgs_iwaa2025}.
Note, however, that the spatial nesting does not imply that water is shared within a broad unit: HUC12 subwatersheds in the same watershed (HUC10), subbasin (HUC8), or basin (HUC6) generally drain to a common outlet, but they do not draw from a common pool of water.

For context, there are about 40,000 ZIP Codes in the contiguous U.S.~\cite{zipcodes_stats_2026}, or roughly one ZIP Code for every two to three HUC12 subwatersheds. Thus, ZIP Code areas and HUC12 subwatersheds are comparable in scale, although their boundaries do not align spatially.

\begin{figure}[!t]
\centering
\begin{subfigure}[b]{0.49\linewidth}
\includegraphics[width=\linewidth]{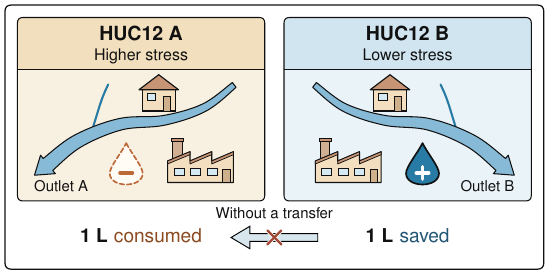}
\caption{Same month, different subwatersheds}\label{fig:concept_a}
\end{subfigure}\hfill
\begin{subfigure}[b]{0.49\linewidth}
\includegraphics[width=\linewidth]{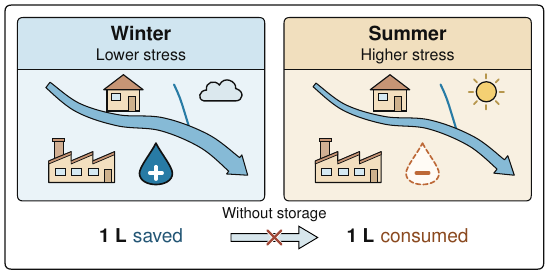}
\caption{Same subwatershed, different months}\label{fig:concept_b}
\end{subfigure}
\caption{Illustrative schematic of why water saved in one place or season may not necessarily offset water consumed in another. (a) The same liter has a larger impact in a higher-stress HUC12 (A) than in a lower-stress one (B), and a liter saved in B does not return to A without an explicit transfer. (b) The same liter has a larger impact in a higher-stress summer than in a lower-stress winter, and a liter saved in winter may not remain for summer without storage.}
\label{fig:concept}
\end{figure}

The WBD also records, for each subwatershed, the subwatershed into which it drains. Linking each subwatershed to its downstream neighbor yields a directed, tree-like network that traces how surface water flows from headwaters to an outlet at the ocean, a closed basin, or a national border. The network determines how the effects of water consumption propagate: water consumed in one subwatershed lowers the streamflow in the subwatersheds downstream of it.

Similar nested water systems with explicit upstream--downstream relationships exist outside the U.S. In Europe, for example, the European Environment Agency's European Catchments and Rivers Network System (ECRINS) delineates about 181,000 functional elementary catchments with a mean area of about 67~km$^2$, comparable in size to HUC12 subwatersheds \cite{eea2012ecrins}.
Globally, HydroBASINS provides 12 nested levels of sub-basins coded using the Pfafstetter system~\cite{lehner2013global}.
In principle, our analysis for the U.S. can thus be extended to other regions using these datasets together with local water-use and power plant data.

The USGS water network does not capture engineered transfers, such as pipelines and canals, or groundwater flow, both of which can move water across subwatershed boundaries.
In the absence of engineered transfers, water in a HUC12 subwatershed flows only downstream through the branching water network~\cite{USGS_Water_HydrologicUnitCode_usgsHydrologicUnits}. As a result, water consumed in one subwatershed can reduce the flow in every subwatershed downstream of it, whereas conserving water in one subwatershed does little to relieve depletion in another that lies upstream or is hydrologically disconnected. For example, two neighboring subwatersheds can drain into flow paths that never meet (Figure~\ref{fig:concept_a}), so water saved in one offers little relief to the other. In this respect, water differs fundamentally from electricity, which is largely interchangeable within a large power region, subject to transmission capacity.

Groundwater is a separate system with its own topology: aquifer boundaries often do not align with surface drainage divides, groundwater moves far more slowly than streamflow, and some aquifers are effectively non-renewable on human timescales. Although these systems interact (e.g., groundwater pumping can reduce nearby streamflow), we
focus on the U.S. water network, whose flow paths are represented by USGS HUC12 subwatersheds, and
leave groundwater impacts to future work.

Moreover, without reservoir storage, water conserved in winter typically flows downstream before summer, when water demand from agriculture, households, and data centers often peaks (Figure~\ref{fig:concept_b}).

\begin{wrapfigure}{R}{0.62\textwidth}
\centering
\begin{subfigure}[b]{0.36\linewidth}
\centering\includegraphics[height=1.25in]{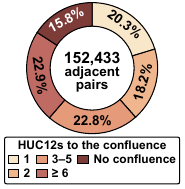}
\caption{\# of HUC12s to the confluence }\label{fig:exchange_a}
\end{subfigure}\hfill\begin{subfigure}[b]{0.63\linewidth}
\centering\includegraphics[height=1.25in]{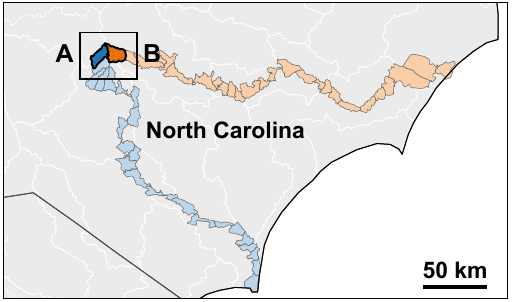}
\caption{Two adjacent subwatersheds with distinct downstream flows}\label{fig:exchange_b}
\end{subfigure}
\caption{ Spatial proximity does not imply hydrologic connectivity. (a) The number of HUC12s from the farther subwatershed of an adjacent pair to the confluence among the 152,433 adjacent HUC12 pairs with no flow path between them: 1 (20.3\%), 2 (18.2\%), 3--5 (22.8\%), and 6 or more (22.9\%). The flow paths of the remaining 15.8\% do not meet within the network. (b) The Harris plant's intake subwatershed White Oak Creek (A) and the neighboring Upper Middle Creek (B) have separate flow paths to the sea (A in blue, B in orange).}
\label{fig:exchange}
\end{wrapfigure}

\textbf{Spatial proximity does not imply hydrologic connectivity.}
An important characteristic of the U.S. water network is that geographically adjacent subwatersheds are often not hydrologically connected.
Of the 258,620 pairs of adjacent HUC12 subwatersheds in the network, which covers the contiguous U.S.\ and its cross-border basins, only 106,187 (41.1\%) are connected, with one subwatershed upstream of the other. Even then, the connection is one-way: water consumed in the downstream subwatershed does not affect the upstream one, so the water network is fundamentally \emph{directed}.

The remaining 152,433 pairs (58.9\%) have no flow path from one subwatershed to the other. For these pairs, Figure~\ref{fig:exchange_a} shows how far downstream their flow paths meet, counted in HUC12s from the farther of the two subwatersheds to the confluence. The confluence is one HUC12 downstream (i.e., both drain into the same HUC12) for 20.3\% of the pairs, two HUC12s for 18.2\%, three to five for 22.8\%, and six or more for 22.9\%. For the remaining 15.8\%, the flow paths never meet within the network (e.g., they may reach the sea through separate outlets).

For example, the Shearon Harris Nuclear Power Plant in North Carolina draws its cooling water from the White Oak Creek subwatershed (A). The neighboring Upper Middle Creek subwatershed (B) lies only 12.4~km away (Figure~\ref{fig:exchange_b}).
Despite their proximity, the two subwatersheds do not share water: subwatershed A drains to the Cape Fear River and B to the Neuse River, along separate flow paths consisting of 25 and 27 subwatersheds, respectively.

\textbf{HUC12 subwatersheds are practical units for water planning and management.}
Because water resources do not follow jurisdictional boundaries such as county or state lines, USGS notes that HUC12-based water use estimates are more relevant to water-resource planning, management, and water-availability modeling~\cite{Water_US_Public_WaterAnalysis_USGS_Report_2025_Medalie2025}. At the federal level, EPA uses HUC12 subwatersheds as the spatial unit of its Preliminary Healthy Watersheds Assessment, noting that most watershed planning occurs at this scale~\cite{Water_HUC12_EPA_HealthyWatershedsAssessments_PHWA_2025}, and USDA's Natural Resources Conservation Service defines the priority areas of its National Water Quality Initiative as HUC12 subwatersheds~\cite{Water_HUC12_USDA_NRCS_NWQI_Webpage_2025}. State and local programs also use the same scale: California's Section 319(h) Nonpoint Source Grant Program asks applicants to describe project watersheds at the HUC12 scale where possible~\cite{Water_HUC12_Planning_California_NPS_2024}, and Iowa County, Wisconsin, prioritizes HUC12 subwatersheds for conservation in its Land and Water Resource Management Plan~\cite{Water_HUC12_IowaCounty_LWRM_2025}. In the private sector, an Alliance for Water Stewardship certification assessment of an industrial facility identifies the site's HUC12 when documenting its water sources, discharges, and hydrologic connections~\cite{Water_HUC12_Alliance_Water_Stewardship_Ecolab_Garyville_2025}.
Therefore, tracing data center water consumption to HUC12 subwatersheds aligns with the scale at which water is planned and managed.

\section{Methodology: Tracing Data Center Water Consumption Across Subwatersheds}\label{sec:methodology}

\begin{figure}[!t]
\centering
\includegraphics[width=\linewidth]{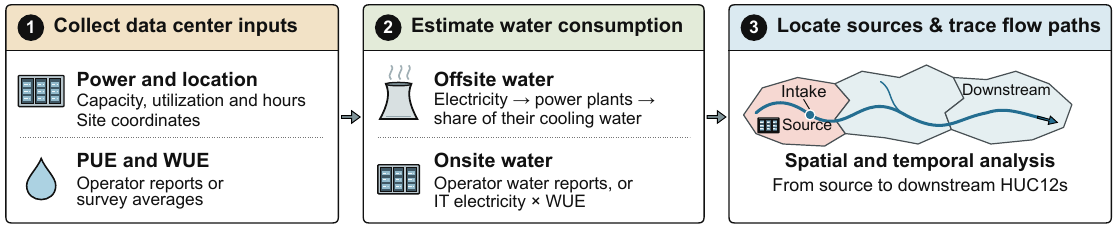}
\caption{Workflow of our water tracing methodology: (1) collect the power capacity, location, PUE, and WUE of each data center, (2) estimate its onsite water consumption and its offsite water consumption at the power plants that supply its electricity, and (3) locate its source HUC12s (the data center's own HUC12 for onsite water and the plant intakes for offsite water) and trace the HUC12s downstream.}
\label{fig:workflow}
\end{figure}

This section describes how we trace the water consumption of each data center in our dataset to the subwatershed level. Figure~\ref{fig:workflow} illustrates the general workflow. Using each data center's power capacity, location, and PUE, we first estimate its electricity consumption and then its onsite (Scope~1) and offsite (Scope~2) water consumption. We then attribute this water consumption to its source subwatersheds and trace the downstream flow paths from each source (Section~\ref{sec:results_metrics}). Appendices~\ref{app:method} and~\ref{app:network} detail the data and methods.

\subsection{Electricity}\label{sec:method_electricity}

We focus our main analysis on 2024, the most recent year for which EIA final data on cooling-water consumption at thermoelectric power plants were available as of September 1, 2026~\cite{eia_thermoelectric_cooling_water,eia923,eia860}.
We use the $N=1{,}451$ data centers in the Aterio dataset~\cite{aterio_datacenters} that were operational in the contiguous U.S.\ as of January 1, 2024. For each facility, the dataset reports its location, facility-level power capacity, and opening date.
In the absence of facility-level data, we assume conservatively that each data center operates at an average utilization of $\mu=50\%$ of its power capacity. This assumption is reasonable for a large-scale analysis: it is consistent with the nation-level utilization set by LBNL~\cite{shehabi2024us} and lies at the lower end of the range adopted in other recent studies~\cite{DataCenter_Carbon_Electricity_Harvard_FrancescaDominici_NatureSustainability_2026_guidi2026assessing,Sustainability_AI_FengqiYou_Cornell_Nature_Sustainability_2025_xiao2025environmental}.

In total, we estimate that the data centers in our sample consumed 128.1~TWh of electricity in 2024, approximately 3.0\% of U.S.\ net electricity generation that year~\cite{eia_electricity_profile_2024}.
Because our estimate scales linearly with the assumed 50\% power capacity utilization, it would increase proportionally
with a higher utilization.
The U.S.\ Environmental Protection Agency's Emissions \& Generation Resource Integrated Database (eGRID) divides the U.S.\ power grid into subregions that are generally smaller than North American Electric Reliability Corporation (NERC) regions but often larger than balancing authorities~\cite{egrid2023}. The eGRID subregion boundaries are drawn to limit electricity imports and exports, so that the electricity demand within a subregion is largely met by power plants in the same subregion. We therefore attribute each data center's electricity demand to the power plants in its corresponding eGRID subregion.
Within each eGRID subregion, we apply average attribution: each data center's demand is allocated to the subregion's power plants in proportion to their actual net generation. For example, a plant that generates 10\% of a subregion's electricity in a month is assigned 10\% of each data center's demand in that subregion for that month.

\subsection{Water Consumption}

We estimate the water consumption for the data centers in our sample based on their locations, electricity demand, and reported site-level water consumption wherever applicable.

\subsubsection{Scope 1: Onsite water}

We estimate each data center's onsite water consumption from the best publicly available evidence, in the following order of priority. First, where available, we use the site-level water data for 2024 reported by two hyperscale operators~\cite{Google_SustainabilityReport_2025,meta2025environmentaldata}. Second, for the other operators in a recent survey~\cite{han2026smallbottle}, we split their U.S.\ water consumption over their data centers by IT energy, and for one more operator that reports its water usage effectiveness (WUE)~\cite{ironmountain2024}, we multiply the IT energy of each of its sites by this WUE. Otherwise, we apply the average WUE and PUE of the 12 operators in the survey~\cite{han2026smallbottle}. Further details are provided in Appendix~\ref{app:water}.

In total, we estimate that the 1,451 data centers in our sample, which used 128.1~TWh of facility-level electricity, consumed 15.17~\bgal of water onsite in 2024, or 0.45~L per kWh of facility-level electricity.
This estimate is based on public disclosures and recently surveyed data center onsite water intensities~\cite{han2026smallbottle} and falls within the range of recent studies.
For comparison, LBNL estimates that U.S.\ data centers consumed about 17.4~\bgal of water onsite in 2023 while using roughly 176~TWh of electricity (0.38~L/kWh)~\cite{shehabi2024us}, whereas the study~\cite{Sustainability_AI_FengqiYou_Cornell_Nature_Sustainability_2025_xiao2025environmental} gives a higher water intensity, estimating 11.6~\bgal of onsite water for 31.3~TWh of facility-level electricity in U.S.\ AI data centers in 2024 under its base-case scenario (1.40~L/kWh).

In the U.S., data centers draw their onsite water primarily from public water systems~\cite{han2026smallbottle}. USGS allocates public supply consumption to the HUC12 subwatersheds of the water service areas where customers are located~\cite{usgs_ps_reanalysis}. For consistency with the USGS public supply estimates (Section~\ref{sec:results_metrics}), we attribute each data center's onsite water consumption to the HUC12 subwatershed in which the data center is located. We classify onsite water by the water sources that operators report (e.g., groundwater or reclaimed water) and treat the remainder as fresh surface water, with one exception where public records show a groundwater-only supply (Appendix~\ref{app:sources}).

Analogous to location-based Scope~2 carbon accounting, which excludes market-based instruments such as renewable energy certificates and carbon offsets, we focus on the physical water consumption attributed to data centers in each subwatershed and do not account for water positive projects. Such projects typically offset water consumption at the basin level on an annual basis and can be located outside the source subwatersheds that supply data centers' onsite water~\cite{Meta_Water_Volumetric_Report_2025,Google_Water_Stewardship_ProjectPortfolio_2025}.

\subsubsection{Scope 2: Offsite water}\label{sec:method_offsite}

EIA reports the monthly cooling water consumption of thermoelectric power plants, mainly those with at least 100~MW of steam-electric capacity, nuclear plants included~\cite{eia_thermoelectric_cooling_water,eia923,eia860}. Following the location-based approach to Scope~2 carbon accounting~\cite{ghg2015scope2}, we combine the EIA data with the electricity attribution described in Section~\ref{sec:method_electricity}. Specifically, in each eGRID subregion~\cite{egrid2023} and month, each data center is assigned a share of each plant's water consumption equal to its share of that plant's net generation. Power plants that do not use water for cooling, such as wind and solar photovoltaic plants, supply part of the data center electricity demand but contribute no water.

We then assign each power plant's water consumption to a source HUC12 subwatershed, using the plant's documented intake or wells, its reported cooling water body, or the plant's location, so that all offsite water consumption is assigned to a source subwatershed (Appendix~\ref{app:sources}).

\subsection{Metrics}\label{sec:results_metrics}

We next introduce the metrics we use to assess data center water consumption at the HUC12 subwatershed level and its effects downstream through the USGS surface water network.

$\bullet$ \textbf{Absolute consumption.} We refer to each HUC12 subwatershed from which data centers draw water, either onsite or offsite, as a \emph{source} subwatershed.
For each source subwatershed $j$ and month $m$, we denote by $W(j,m)$ the volume of water consumption for data centers, whether onsite or offsite. At a source subwatershed, $W(j,m)$ includes both surface water and groundwater.
We report $W(j,m)$ both by month and summed over the year. Unless otherwise noted, water consumption refers to this absolute consumption throughout our analysis.

$\bullet$ \textbf{Stress-weighted consumption.} The absolute water consumption does not account for local water scarcity. We therefore
follow the literature \cite{Shaolei_Water_Stress_Balance_eEnergy_2026,Water_Wise_Carbon_Water_YankaiJiang_DeveshTiwari_PPoPP_2025_10.1145/3710848.3710891,Water_StressWeighted_SustainableComputing_DingYi_2025_10.1145/3757892.3757904}
and report \emph{stress}-weighted consumption, obtained by multiplying the water consumed for data centers in each source subwatershed and month by the corresponding monthly characterization factor (CF) of the AWARE-US model~\cite{lee2019awareus}:
\begin{equation}
\widetilde{W}(j,m) = \mathrm{CF}(j,m)\, W(j,m), \label{eq:stress}
\end{equation}
where $W(j,m)$ is the water consumed for data centers in source subwatershed $j$ in month $m$ of 2024. AWARE-US provides monthly CFs for nearly every county in the contiguous U.S., defined as the ratio of the U.S.\ average available water remaining per unit area (water availability minus human and environmental water demand) to that of the county in the given month, capped at 100. Generally, a CF above 1 indicates that the county is more water-stressed than the U.S.\ average in that month. For the few counties without a CF, we use that of the nearest county with data.

$\bullet$ \textbf{Relative consumption.} Absolute water consumption alone does not show how large data center consumption is compared with other water uses in the same subwatershed. To place data center water consumption in local context, we therefore also report the \emph{relative consumption}. For HUC12 subwatershed $j$ and month $m$, it is defined as
\begin{equation}
r(j,m) = \frac{W(j,m)}{L(j,m)}, \label{eq:share}
\end{equation}
where $W(j,m)$ is the water consumed for data centers in subwatershed $j$ in month $m$ of 2024, and $L(j,m)$ is the reference consumption over the same subwatershed.

The reference consumption $L(j,m)$ covers the three largest water-use categories, which together account for about 90\% of U.S.\ water withdrawals~\cite{usgs_wateruse2020}. For public supply and crop irrigation, we use the USGS monthly HUC12 estimates for 2020, the most recent year available~\cite{usgs_wateruse2020}. For thermoelectric power, we replace the USGS 2020 estimates with the monthly plant-level cooling water consumption reported to EIA for 2024~\cite{eia_thermoelectric_cooling_water,eia923,eia860}, which matches the year of our analysis (Section~\ref{sec:methodology}).
For the annual relative consumption, we sum $W(j,m)$ and $L(j,m)$ separately over the 12 months before taking the ratio.

Relative consumption indicates how large data center water consumption is compared with that of all major water users in the same place. Note that it measures the share of local water consumption rather than water scarcity, which also depends on water availability.

$\bullet$ \textbf{Streamflow reduction.} Because surface water consumed in a source subwatershed reduces the flow in every subwatershed downstream of it, we also measure this reduction relative to the streamflow in each downstream subwatershed, reflecting the impact of data center water consumption on water availability.
 Specifically, for downstream subwatershed $k$ and month $m$, we define the streamflow reduction as
\begin{equation}
s(k,m) = \frac{\sum_{i \in \mathcal{U}(k)} W_0(i,m)}{Q(k,m)}, \label{eq:streamflow}
\end{equation}
where $\mathcal{U}(k)$ is the set of source subwatersheds located upstream of subwatershed $k$, $W_0(i,m)$ is the \emph{surface} water consumed for data centers in source subwatershed $i$ in month $m$ (as surface water consumption directly reduces the streamflow along the flow path below a source subwatershed), and $Q(k,m)$ is the streamflow at the outlet of subwatershed $k$ in month $m$~\cite{miller2024waterbudget}. Thus, $s(k,m)$ captures the combined effect of all data center water consumption upstream of $k$. We compute $s(k,m)$ only for the downstream subwatersheds that are not sources themselves.

We find $\mathcal{U}(k)$ by following the downstream links between HUC12 subwatersheds in the Watershed Boundary Dataset (October 2020)~\cite{usgs_wbd}, since the water consumed at a source lowers the streamflow of every subwatershed on its flow path. $W_0(i,m)$ comes from the source subwatersheds of Section~\ref{sec:methodology}. $Q(k,m)$ is the monthly streamflow that USGS gives for each subwatershed in its National Water Availability Assessment (NWAA), from October 2009 to September 2020~\cite{miller2024waterbudget}. More details on the metrics are given in Appendix~\ref{app:network}.

\section{Results}\label{sec:results}

In this section, we present the results of tracing the water consumption of the 1,451 data centers in our sample in 2024. We first give an overview of their electricity use, Scope~2 carbon emissions, and water consumption (Section~\ref{sec:results_overview}), showing that their 37.94~Bgal of water consumption, 60\% of which is offsite at power plants, does not follow their electricity or carbon. We then show where the water is consumed across source HUC12 subwatersheds (Section~\ref{sec:results_spatial}): the fresh water is drawn from only 857 subwatersheds, and volume, water scarcity, and the share of local consumption each point to different ones. Next, we show how the water consumption varies from month to month (Section~\ref{sec:results_temporal}), peaking in July and August at about 35\% above the monthly average across sources. Finally, we show how it affects the streamflow of the subwatersheds downstream (Section~\ref{sec:results_downstream}), reaching 3,849 subwatersheds, home to 42.2 million residents, with impacts that depend on each source and on the streamflow of the month.

\subsection{Overview}\label{sec:results_overview}

Table~\ref{tab:overview} summarizes the electricity consumption, Scope~2 CO$_2$ emissions, and water consumption of the 1,451 data centers in our sample in 2024.
These data centers include most of the largest in the U.S. (as of January 1, 2024), and their 128.1 TWh
of electricity is about three-quarters of LBNL’s estimate for all U.S. data centers in 2023 \cite{shehabi2024us}.
We report electricity and carbon only for context and as a reference for the scale of data center operations; our analysis and metrics (Section~\ref{sec:results_metrics}) focus on water. As we show below, the power plants with the most electricity or carbon attributed to data centers are often not those with the most water. Data center water consumption therefore cannot be necessarily inferred from electricity or carbon and must be evaluated separately.

\begin{table}[!t]
\centering\footnotesize\setlength{\tabcolsep}{3.5pt}
\caption{Overview of estimated data center electricity use, Scope~2 CO$_2$ emissions, and water consumption in 2024. Source HUC12s are subwatersheds that supply freshwater for onsite or offsite use. Source-level metrics cover freshwater consumption, and downstream metrics cover consumption of fresh surface water. Power plant water-use metrics include all types of cooling water. Electricity shares are relative to 2024 U.S.\ net electricity generation~\cite{eia_electricity_profile_2024} and end-use energy consumption~\cite{EIA_MonthlyEnergyReview_2026_11}, and the CO$_2$ share is  relative to 2024 gross U.S.\ greenhouse gas emissions
 from the electric power sector and from all sectors combined, respectively~\cite{umd2026ghgia}.
 Freshwater shares are relative to freshwater consumption in the contiguous U.S.\ for public supply (onsite), thermoelectric power (offsite), and crop irrigation, public supply, and thermoelectric power combined (total), using annual averages over water years 2010--2020 for public supply and crop irrigation~\cite{Water_US_Public_WaterAnalysis_USGS_Report_2025_Medalie2025} and the 2024 cooling water reported to EIA for thermoelectric power~\cite{eia_thermoelectric_cooling_water,eia923,eia860}. The temporal rows use the monthly freshwater consumption summed over all sources.}
 \label{tab:overview}
\begin{tabular}{@{}llrrr@{}}
\toprule
 & & Onsite & Offsite & Total \\
\midrule
\multirow{7}{*}{\textbf{Electricity}}
 & Data center facilities & -- & -- & 1,451 \\
 & Electricity use (TWh) & -- & -- & 128.1 \\
 & \quad Share of U.S. electricity generation (\%) & -- & -- & 3.0 \\
 & \quad Share of U.S. end-use energy consumption (\%) & -- & -- & 0.58 \\
 & Facilities accounting for half of data center electricity use & -- & -- & 236 \\
 & Power plants supplying data centers & -- & -- & 10,938 \\
 & Power plants supplying half of data center electricity & -- & -- & 140 \\
 & Supplying power plants that consume cooling water & -- & -- & 501 \\
\midrule
\multirow{4}{*}{\textbf{Carbon}}
& Location-based Scope~2 emissions (Mt CO$_2$) & -- & -- & 39.6 \\
 & \quad Share of gross U.S.\ power sector greenhouse gas emissions (\%) & -- & -- & 2.7 \\
 & \quad Share of gross U.S.\ greenhouse gas emissions (\%) & -- & -- & 0.64 \\
 & CO$_2$-emitting power plants supplying data centers & -- & -- & 2,100 \\
 & Power plants for half of data center Scope~2 CO$_2$ emissions & -- & -- & 73 \\
 \midrule
\multirow{4}{*}{\textbf{Water}}
 & Total water consumption (Bgal) & 15.17 & 22.77 & 37.94 \\
 & \quad Freshwater consumption (Bgal) & 14.70 & 19.81 & 34.51 \\
 & \qquad Share of freshwater consumption in corresponding sectors (\%) & 0.95 & 2.5 & 0.12 \\
 & \qquad With hydropower in data centers and U.S.\ total (\%, Appendix~\ref{app:hydro_share}) & -- & -- & 0.49 \\
 & \quad Fresh surface water consumption (Bgal) & 14.51 & 17.54 & 32.05 \\
\cmidrule{2-5}
\multirow{4}{*}{\shortstack[l]{\textit{Spatial}\\\textit{distribution}}}
 & Source HUC12s & 516 & 365 & 857 \\
 & Source HUC12s for half of data center freshwater consumption & 21 & 35 & 55 \\
 & Stress-weighted freshwater consumption (Bgal) & 207.0 & 199.8 & 406.7 \\
 & Source HUC12s with relative consumption $\geq 10\%$ & 87 & 19 & 106 \\
\cmidrule{2-5}
\multirow{2}{*}{\shortstack[l]{\textit{Temporal}\\\textit{variation}}}
 & Peak month(s) of data center freshwater consumption &  August & August & August \\
 & Peak-to-average ratio of monthly freshwater consumption & 1.41 & 1.15 & 1.26 \\
 & Peak-to-average ratio of monthly stress-weighted consumption & 3.52&  1.90& 2.73 \\
\cmidrule{2-5}
\multirow{5}{*}{\shortstack[l]{\textit{Downstream}\\\textit{impact}}}
 & Downstream HUC12s & 2,971 & 2,427 & 3,849 \\
 & Downstream residents (millions, 2020 Census~\cite{census2020}) & 38.7 & 15.2 & 42.2 \\
 & HUC12s with monthly streamflow reduction $\geq 10\%$ / residents ($10^3$) & & & \\
 & \quad Mean across August streamflows, 2010--2020 & 2.8 / 45.1 & 3.2 / 16.1 & 6.0 / 61.1 \\
 & \quad Using August 2011 streamflow & 7 / 86.3 & 14 / 105.4 & 21 / 191.7 \\
\bottomrule
\end{tabular}
\end{table}

\begin{figure}[!t]
\centering
\begin{subfigure}[b]{\linewidth}
\centering\includegraphics[width=\linewidth]{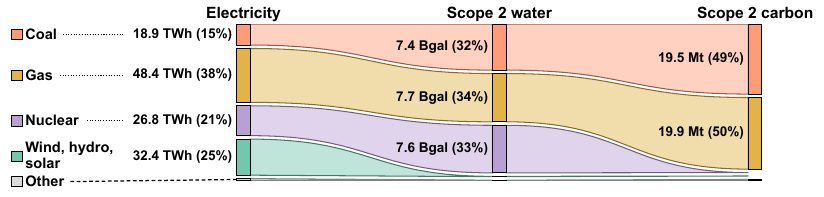}
\caption{Electricity, Scope 2 water, and Scope 2 carbon emissions }\label{fig:flow}
\end{subfigure}
\par\medskip
\begin{subfigure}[b]{0.32\linewidth}
\centering\includegraphics[width=\linewidth]{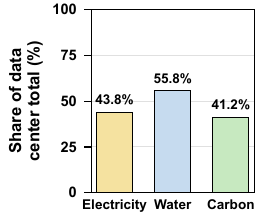}
\caption{Top 100 plants by electricity}\label{fig:ring_e}
\end{subfigure}\hfill\begin{subfigure}[b]{0.32\linewidth}
\centering\includegraphics[width=\linewidth]{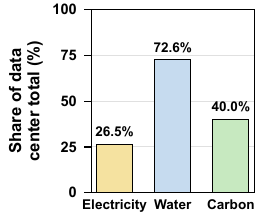}
\caption{Top 100 plants by water}\label{fig:ring_w}
\end{subfigure}\hfill\begin{subfigure}[b]{0.32\linewidth}
\centering\includegraphics[width=\linewidth]{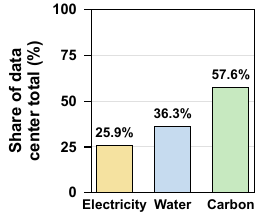}
\caption{Top 100 plants by carbon}\label{fig:ring_c}
\end{subfigure}
\caption{Electricity, Scope 2 water consumption (all types), and Scope 2 carbon emissions of data centers at the power plants: (a) all plants that generate electricity for data centers, by technology, as a share of each total (coal provides 15\% of the electricity but 49\% of the carbon, and nuclear provides 21\% of the electricity and 33\% of the water but no carbon), and (b)--(d) the 100 plants with the most electricity, water, and carbon of data centers, with their shares of the electricity, water, and carbon of all data centers: 43.8\%, 55.8\%, and 41.2\%; 26.5\%, 72.6\%, and 40.0\%; and 25.9\%, 36.3\%, and 57.6\%.}
\label{fig:bins_elec}
\end{figure}

\begin{figure}[!t]
\centering
\begin{subfigure}[t]{0.493\linewidth}
\centering\includegraphics[width=\linewidth]{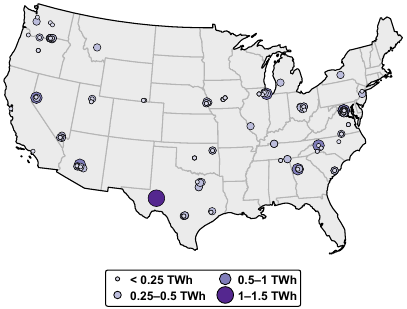}
\caption{Data center electricity}\label{fig:links_a}
\end{subfigure}\hfill\begin{subfigure}[t]{0.493\linewidth}
\centering\includegraphics[width=\linewidth]{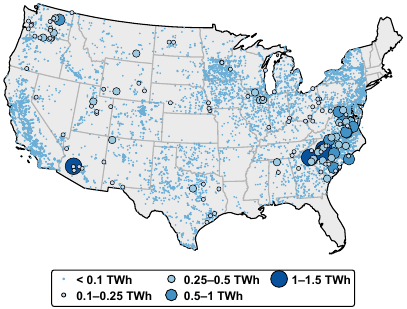}
\caption{Power plants supplying the 236 data centers}\label{fig:links_b}
\end{subfigure}
\caption{Data centers and power plants by annual electricity: (a) the 236 data centers that use half of the data center electricity (64.3 of 128.1~TWh) and (b) the 8,985 power plants that generate the electricity of these 236 facilities (64.3~TWh), with the plants that supply less than 0.1~TWh each drawn as dots.}
\label{fig:electricity_locations}
\end{figure}

\begin{table}[!t]
\caption{The ten power plants with the most electricity, Scope 2 water consumption (all types), and Scope 2 carbon emissions attributed to data centers: electricity (GWh), water (Mgal), and carbon emissions (kt CO$_2$) for data centers. Cells are colored by rank in each column, from green (lowest) to red (highest); zeros are not colored, and ``--'' marks a plant without reported cooling water.}\label{tab:elec}
\centering\fontsize{5.5pt}{6.5pt}\selectfont\setlength{\tabcolsep}{0.8pt}\renewcommand{\arraystretch}{1.1}
\begin{subtable}[t]{0.325\linewidth}
\centering
\begin{tabular*}{\linewidth}{@{\extracolsep{\fill}}ll!{\color{white}\vrule width 0.3pt}r!{\color{white}\vrule width 0.3pt}r!{\color{white}\vrule width 0.3pt}r@{}}
\toprule
\textbf{Plant} & \textbf{State} & \textbf{GWh} & \textbf{Mgal} & \textbf{kt CO$_2$} \\
\midrule
Oconee & SC & \cellcolor{rank4}2,533 & 0 & 0 \\ \noalign{\color{white}\hrule height 0.3pt}%
McGuire & NC & \cellcolor{rank4}2,348 & 0 & 0 \\ \noalign{\color{white}\hrule height 0.3pt}%
Catawba & SC & \cellcolor{rank3}2,131 & \cellcolor{rank4}1,377 & 0 \\ \noalign{\color{white}\hrule height 0.3pt}%
North Anna & VA & \cellcolor{rank3}1,864 & 0 & 0 \\ \noalign{\color{white}\hrule height 0.3pt}%
Brunswick & NC & \cellcolor{rank2}1,821 & 0 & 0 \\ \noalign{\color{white}\hrule height 0.3pt}%
Palo Verde & AZ & \cellcolor{rank2}1,558 & \cellcolor{rank4}1,084 & 0 \\ \noalign{\color{white}\hrule height 0.3pt}%
Surry & VA & \cellcolor{rank1}1,487 & 0 & 0 \\ \noalign{\color{white}\hrule height 0.3pt}%
Greensville & VA & \cellcolor{rank1}1,307 & -- & \cellcolor{rank4}454 \\ \noalign{\color{white}\hrule height 0.3pt}%
Grand Coulee & WA & \cellcolor{rank0}1,133 & -- & 0 \\ \noalign{\color{white}\hrule height 0.3pt}%
Sherwood Smith & NC & \cellcolor{rank0}1,089 & \cellcolor{rank3}170 & \cellcolor{rank4}451 \\
\bottomrule
\end{tabular*}
\caption{By electricity}\label{tab:three_e}
\end{subtable}\hfill%
\begin{subtable}[t]{0.325\linewidth}
\centering
\begin{tabular*}{\linewidth}{@{\extracolsep{\fill}}ll!{\color{white}\vrule width 0.3pt}r!{\color{white}\vrule width 0.3pt}r!{\color{white}\vrule width 0.3pt}r@{}}
\toprule
\textbf{Plant} & \textbf{State} & \textbf{GWh} & \textbf{Mgal} & \textbf{kt CO$_2$} \\
\midrule
Catawba & SC & \cellcolor{rank4}2,131 & \cellcolor{rank4}1,377 & 0 \\ \noalign{\color{white}\hrule height 0.3pt}%
Palo Verde & AZ & \cellcolor{rank4}1,558 & \cellcolor{rank4}1,084 & 0 \\ \noalign{\color{white}\hrule height 0.3pt}%
Cross & SC & \cellcolor{rank3}979 & \cellcolor{rank3}565 & \cellcolor{rank4}952 \\ \noalign{\color{white}\hrule height 0.3pt}%
Harris & NC & \cellcolor{rank3}885 & \cellcolor{rank3}564 & 0 \\ \noalign{\color{white}\hrule height 0.3pt}%
Columbia & WA & \cellcolor{rank2}740 & \cellcolor{rank2}549 & 0 \\ \noalign{\color{white}\hrule height 0.3pt}%
South Texas & TX & \cellcolor{rank1}491 & \cellcolor{rank2}538 & 0 \\ \noalign{\color{white}\hrule height 0.3pt}%
Byron & IL & \cellcolor{rank0}487 & \cellcolor{rank1}365 & 0 \\ \noalign{\color{white}\hrule height 0.3pt}%
Colstrip & MT & \cellcolor{rank2}666 & \cellcolor{rank1}353 & \cellcolor{rank4}704 \\ \noalign{\color{white}\hrule height 0.3pt}%
Prairie Island & MN & \cellcolor{rank0}240 & \cellcolor{rank0}337 & 0 \\ \noalign{\color{white}\hrule height 0.3pt}%
Jim Bridger & WY & \cellcolor{rank1}572 & \cellcolor{rank0}337 & \cellcolor{rank3}503 \\
\bottomrule
\end{tabular*}
\caption{By water}\label{tab:three_w}
\end{subtable}\hfill%
\begin{subtable}[t]{0.325\linewidth}
\centering
\begin{tabular*}{\linewidth}{@{\extracolsep{\fill}}ll!{\color{white}\vrule width 0.3pt}r!{\color{white}\vrule width 0.3pt}r!{\color{white}\vrule width 0.3pt}r@{}}
\toprule
\textbf{Plant} & \textbf{State} & \textbf{GWh} & \textbf{Mgal} & \textbf{kt CO$_2$} \\
\midrule
Cross & SC & \cellcolor{rank3}979 & \cellcolor{rank4}565 & \cellcolor{rank4}952 \\ \noalign{\color{white}\hrule height 0.3pt}%
Roxboro & NC & \cellcolor{rank2}765 & 0 & \cellcolor{rank4}767 \\ \noalign{\color{white}\hrule height 0.3pt}%
Colstrip & MT & \cellcolor{rank1}666 & \cellcolor{rank4}353 & \cellcolor{rank3}704 \\ \noalign{\color{white}\hrule height 0.3pt}%
Belews Creek & NC & \cellcolor{rank3}1,083 & \cellcolor{rank2}87 & \cellcolor{rank3}668 \\ \noalign{\color{white}\hrule height 0.3pt}%
Marshall (NC) & NC & \cellcolor{rank2}851 & \cellcolor{rank1}37 & \cellcolor{rank2}661 \\ \noalign{\color{white}\hrule height 0.3pt}%
Jim Bridger & WY & \cellcolor{rank1}572 & \cellcolor{rank3}337 & \cellcolor{rank2}503 \\ \noalign{\color{white}\hrule height 0.3pt}%
Mt Storm & WV & \cellcolor{rank0}463 & 0 & \cellcolor{rank1}469 \\ \noalign{\color{white}\hrule height 0.3pt}%
Greensville & VA & \cellcolor{rank4}1,307 & -- & \cellcolor{rank1}454 \\ \noalign{\color{white}\hrule height 0.3pt}%
Sherwood Smith & NC & \cellcolor{rank4}1,089 & \cellcolor{rank3}170 & \cellcolor{rank0}451 \\ \noalign{\color{white}\hrule height 0.3pt}%
Winyah & SC & \cellcolor{rank0}414 & \cellcolor{rank2}163 & \cellcolor{rank0}426 \\
\bottomrule
\end{tabular*}
\caption{By carbon}\label{tab:three_c}
\end{subtable}

\end{table}

\subsubsection{Electricity}\label{sec:results_electricity}

At an average utilization of 50\%, the 1,451 data centers, with 29.2~GW of power capacity, consumed an estimated 128.1~TWh of electricity in 2024, approximately 3.0\% of U.S.\ net electricity generation~\cite{eia_electricity_profile_2024} and
0.58\% of total U.S.\ end-use energy consumption  \cite{EIA_MonthlyEnergyReview_2026_11}.

Under average attribution, this electricity is supplied by 10,938 power plants in the 21 eGRID subregions where the data centers are located, and 140 of these plants (1.3\%) supply half of it. By technology, natural gas supplies 38\% of the data center electricity; wind, hydro, and solar 25\%; nuclear 21\%; and coal 15\% (Figure~\ref{fig:flow}).

Only 501 of the 10,938 plants report positive cooling-water consumption in the months they supply data centers. The others report zero, leave it blank, or have no cooling-water record because they use little or no cooling water or fall outside EIA's cooling-water reporting.

Both the data centers and the power plants that supply them are geographically concentrated, but not in the same places (Figure~\ref{fig:electricity_locations}). Half of the data center electricity (64.3~TWh) is used by 236 facilities (16.3\%), which cluster in a few hubs such as Northern Virginia, eastern Oregon, central Ohio, Phoenix, Chicago, and Omaha--Council Bluffs (Figure~\ref{fig:links_a}). The electricity of these 236 facilities (64.3~TWh) is generated by 8,985 power plants with a different geography (Figure~\ref{fig:links_b}). In the East, this generation is concentrated in large plants in Virginia and the Carolinas, including several nuclear plants that each supply more than 1~TWh to data centers (Table~\ref{tab:elec}). In the West, it comes from the Palo Verde nuclear plant in Arizona and from plants spread across the Pacific Northwest and the Mountain states. Many of these plants are hundreds of kilometers from the data centers they supply, often in another state. The offsite water consumed to generate a data center's electricity is therefore drawn from subwatersheds that can be far from the data center itself, which is why we trace it to the water sources of the power plants (Section~\ref{sec:method_offsite}).

\subsubsection{Scope 2 Carbon Emissions}\label{sec:results_carbon}

Under location-based accounting, the data center electricity is associated with 39.6~Mt of CO$_2$ in 2024, or 0.31~t per MWh, emitted by 2,100 power plants, 73 of which contribute to half of the emissions. For context, 39.6~Mt of CO$_2$ is about 2.7\% of the greenhouse gas emissions of the U.S.\ electric power sector and 0.64\% of gross U.S.\ all-sector greenhouse gas emissions in 2024~\cite{umd2026ghgia}, and comparable to the CO$_2$ emissions of the entire electric power sector of Illinois (38.6~Mt) or Georgia (40.1~Mt)~\cite{eia_seds_co2_2024}.
The average Scope~2 carbon intensity of the data centers in our sample, 0.31~t CO$_2$ per MWh, is about 13\% lower than the U.S.\ average of 0.36~t per MWh~\cite{eia_electricity_profile_2024}, reflecting the generation mix of the eGRID subregions that supply them. Appendix~\ref{app:plants} details how we estimate the Scope~2 CO$_2$ emissions.

Coal and natural gas plants account for nearly all of these emissions: coal generates 15\% of the data center electricity but emits 49\% of its CO$_2$, and natural gas generates 38\% and emits 50\% (Figure~\ref{fig:flow}).

\subsubsection{Water Consumption}\label{sec:results_overview_water}

The data centers consumed 37.94~\bgal of water in 2024. Offsite water at power plants accounts for 22.77~\bgal (60\%), more than the 15.17~\bgal consumed onsite. Of the total, 34.51~\bgal is fresh water, including 32.05~\bgal of fresh surface water; the rest is reclaimed, saline or brackish, or other water.

Our offsite estimate covers only the cooling water of thermoelectric plants that report to EIA and excludes evaporation from hydropower reservoirs, so it is not directly comparable with LBNL's estimate of more than 200~\bgal of offsite water, which includes hydropower~\cite{shehabi2024us}.

\textbf{Water does not follow electricity or carbon.} The power plants that matter most for data center water are often not those that matter most for electricity or carbon (Figure~\ref{fig:bins_elec} and Table~\ref{tab:elec}). By technology, coal, natural gas, and nuclear plants each account for about one-third of the offsite water, even though they generate 15\%, 38\%, and 21\% of the data center electricity, respectively. Nuclear plants emit no CO$_2$ but consume 33\% of the offsite water, whereas wind, hydro, and solar generate 25\% of the electricity with only 0.24\% of the water (excluding hydropower reservoir evaporation).

Even within one technology, water depends on the cooling system: five of the ten plants that supply the most electricity to data centers, all nuclear, report no cooling water consumption, whereas Catawba, another nuclear plant, consumes the most water for data centers (1,377~Mgal). Across plants, the 100 plants with the most data center water account for 72.6\% of the offsite water but only 26.5\% of the electricity and 40.0\% of the CO$_2$, while the 100 plants with the most CO$_2$ account for only 36.3\% of the water. Low-carbon electricity, for example from nuclear plants with cooling towers, can thus still consume substantial water, and decisions that reduce electricity or carbon do not necessarily reduce water consumption.

Data center water consumption is also concentrated in place and time, and its effects extend downstream. The fresh water comes from 857 source HUC12s, about 1\% of the 86,733 in the contiguous U.S.\ and its cross-border basins, and 55 of them supply half of it (Section~\ref{sec:results_spatial}). At 106 sources, data center water consumption is at least 10\% of the reference consumption. Water consumption peaks in August, at 1.26 times the monthly average in total and 1.41 times for onsite water (Section~\ref{sec:results_temporal}). The surface water consumed at the sources reduces the streamflow of 3,849 downstream HUC12s, home to 42.2 million residents; with the streamflow of August 2011, the reduction reaches at least 10\% in 21 of them, home to about 192,000 residents (Section~\ref{sec:results_downstream}).

\begin{figure}[!t]
\centering
\begin{subfigure}[b]{0.325\linewidth}
\centering\includegraphics[width=\linewidth]{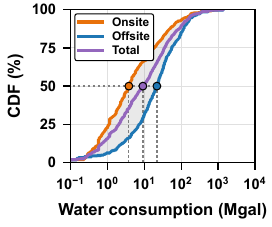}
\caption{Water by HUC12}\label{fig:bins_a}
\end{subfigure}\hfill\begin{subfigure}[b]{0.325\linewidth}
\centering\includegraphics[width=\linewidth]{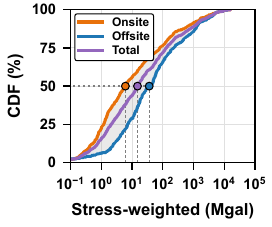}
\caption{Stress-weighted consumption}\label{fig:bins_stress}
\end{subfigure}\hfill\begin{subfigure}[b]{0.325\linewidth}
\centering\includegraphics[width=\linewidth]{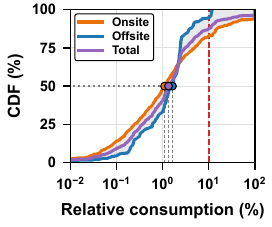}
\caption{Relative consumption}\label{fig:bins_b}
\end{subfigure}
\caption{Water consumption of data centers by source HUC12: (a) annual water consumption at the 857 source HUC12s, (b) annual stress-weighted consumption at the same sources, and (c) relative consumption at the 854 with reference consumption. Dots mark the medians.}
\label{fig:bins}
\end{figure}

\subsection{Spatial Distribution of Water Consumption}\label{sec:results_spatial}

We now show where data center water is consumed, using the three source-level metrics of Section~\ref{sec:results_metrics}: absolute, stress-weighted, and relative consumption. Each metric highlights a different set of subwatersheds.

\textbf{Data center water is drawn from a small number of source HUC12s.} The 34.51~\bgal of fresh water consumed for data centers comes from 857 source HUC12s, about 1\% of the 86,733 HUC12s in the contiguous U.S.\ and its cross-border basins. Onsite water lies in the 516 HUC12s that host data centers, and offsite water in the 365 HUC12s from which power plants draw their fresh cooling water; 24 HUC12s hold both.

\begin{table}[!t]
\caption{The ten source HUC12s with the most water consumption and with the most AWARE-US weighted water consumption. Relative is relative consumption, and the AWARE-US factor is the water scarcity factor of the county. Year is the annual value (for the AWARE-US factor, the mean of the monthly factors weighted by the monthly water consumption), and Month the mean $\pm$ standard deviation over the 12 months. Cells are colored by rank in each column.}\label{tab:top}
\centering\fontsize{4.5pt}{5.3pt}\selectfont\setlength{\tabcolsep}{0.8pt}\renewcommand{\arraystretch}{1.1}
\begin{subtable}[t]{0.485\linewidth}
\centering
\begin{tabular*}{\linewidth}{@{\extracolsep{\fill}}lll!{\color{white}\vrule width 0.3pt}>{\raggedleft\arraybackslash}p{0.86cm}!{\color{white}\vrule width 0.3pt}>{\raggedleft\arraybackslash}p{0.86cm}!{\color{white}\vrule width 0.3pt}>{\raggedleft\arraybackslash}p{0.86cm}!{\color{white}\vrule width 0.3pt}>{\raggedleft\arraybackslash}p{0.86cm}@{}}
\toprule
\multirow{2}{*}{\textbf{HUC12}} & \multirow{2}{*}{\textbf{State}} & \multirow{2}{*}{\textbf{Type}} & \multicolumn{2}{c}{\textbf{Mgal}} & \multicolumn{2}{c}{\textbf{Relative}} \\
\cmidrule{4-5}\cmidrule{6-7}
& & & \textbf{Year} & \textbf{Month} & \textbf{Year} & \textbf{Month} \\
\midrule
Lake Wylie & SC & Offsite & \cellcolor{rank4}1,377 & \cellcolor{rank4}115$\pm$20 & \cellcolor{rank1}11\% & \cellcolor{rank2}12$\pm$1.5\% \\ \noalign{\color{white}\hrule height 0.3pt}%
Beaverdam Run & VA & Onsite & \cellcolor{rank4}987 & \cellcolor{rank4}82$\pm$18 & \cellcolor{rank4}100\% & \cellcolor{rank3}99$\pm$3.2\% \\ \noalign{\color{white}\hrule height 0.3pt}%
Back R. & SC & Onsite & \cellcolor{rank3}776 & \cellcolor{rank3}65$\pm$1 & \cellcolor{rank4}100\% & \cellcolor{rank4}100$\pm$0.0\% \\ \noalign{\color{white}\hrule height 0.3pt}%
Pony Cr. Ditch & IA & Onsite & \cellcolor{rank3}682 & \cellcolor{rank3}57$\pm$1 & \cellcolor{rank4}100\% & \cellcolor{rank4}100$\pm$0.0\% \\ \noalign{\color{white}\hrule height 0.3pt}%
Lower Chouteau Cr. & OK & Onsite & \cellcolor{rank2}661 & \cellcolor{rank2}55$\pm$1 & \cellcolor{rank4}100\% & \cellcolor{rank4}100$\pm$0.0\% \\ \noalign{\color{white}\hrule height 0.3pt}%
Lake Moultrie & SC & Offsite & \cellcolor{rank2}565 & \cellcolor{rank2}47$\pm$8 & \cellcolor{rank1}11\% & \cellcolor{rank2}12$\pm$1.5\% \\ \noalign{\color{white}\hrule height 0.3pt}%
White Oak Cr. & NC & Offsite & \cellcolor{rank1}564 & \cellcolor{rank1}47$\pm$7 & \cellcolor{rank2}12\% & \cellcolor{rank2}12$\pm$1.5\% \\ \noalign{\color{white}\hrule height 0.3pt}%
Columbia R. & WA & Offsite & \cellcolor{rank1}549 & \cellcolor{rank1}46$\pm$6 & \cellcolor{rank0}4.3\% & \cellcolor{rank0}5.2$\pm$2.0\% \\ \noalign{\color{white}\hrule height 0.3pt}%
Colorado R. & TX & Offsite & \cellcolor{rank0}538 & \cellcolor{rank0}45$\pm$62 & \cellcolor{rank0}2.7\% & \cellcolor{rank0}1.5$\pm$1.4\% \\ \noalign{\color{white}\hrule height 0.3pt}%
South Papillion Cr. & NE & Onsite & \cellcolor{rank0}417 & \cellcolor{rank0}35$\pm$1 & \cellcolor{rank2}45\% & \cellcolor{rank2}73$\pm$37\% \\
\bottomrule
\end{tabular*}
\caption{By water}\label{tab:top_a}
\end{subtable}\hfill%
\begin{subtable}[t]{0.485\linewidth}
\centering
\begin{tabular*}{\linewidth}{@{\extracolsep{\fill}}lll!{\color{white}\vrule width 0.3pt}>{\raggedleft\arraybackslash}p{0.86cm}!{\color{white}\vrule width 0.3pt}>{\raggedleft\arraybackslash}p{0.86cm}!{\color{white}\vrule width 0.3pt}>{\raggedleft\arraybackslash}p{0.86cm}!{\color{white}\vrule width 0.3pt}>{\raggedleft\arraybackslash}p{0.86cm}@{}}
\toprule
\multirow{2}{*}{\textbf{HUC12}} & \multirow{2}{*}{\textbf{State}} & \multirow{2}{*}{\textbf{Type}} & \multicolumn{2}{c}{\textbf{AWARE-US factor}} & \multicolumn{2}{c}{\textbf{Weighted Mgal}} \\
\cmidrule{4-5}\cmidrule{6-7}
& & & \textbf{Year} & \textbf{Month} & \textbf{Year} & \textbf{Month} \\
\midrule
Old Maid Spring & TX & Onsite & \cellcolor{rank4}100 & \cellcolor{rank4}100$\pm$0.00 & \cellcolor{rank4}16.0k & \cellcolor{rank4}1,330$\pm$29 \\ \noalign{\color{white}\hrule height 0.3pt}%
Gila Bend & AZ & Offsite & \cellcolor{rank3}93 & \cellcolor{rank4}92$\pm$20 & \cellcolor{rank4}13.2k & \cellcolor{rank4}1,097$\pm$393 \\ \noalign{\color{white}\hrule height 0.3pt}%
City of Phoenix & AZ & Onsite & \cellcolor{rank2}92 & \cellcolor{rank4}92$\pm$20 & \cellcolor{rank3}11.7k & \cellcolor{rank3}974$\pm$217 \\ \noalign{\color{white}\hrule height 0.3pt}%
White Tank & AZ & Onsite & \cellcolor{rank3}93 & \cellcolor{rank4}92$\pm$20 & \cellcolor{rank3}9,904 & \cellcolor{rank3}825$\pm$311 \\ \noalign{\color{white}\hrule height 0.3pt}%
Arizona Canal & AZ & Onsite & \cellcolor{rank2}92 & \cellcolor{rank4}92$\pm$20 & \cellcolor{rank2}9,671 & \cellcolor{rank2}806$\pm$179 \\ \noalign{\color{white}\hrule height 0.3pt}%
South Papillion Cr. & NE & Onsite & \cellcolor{rank0}23 & \cellcolor{rank0}23$\pm$36 & \cellcolor{rank2}9,595 & \cellcolor{rank2}800$\pm$1,279 \\ \noalign{\color{white}\hrule height 0.3pt}%
South Tank & AZ & Offsite & \cellcolor{rank4}97 & \cellcolor{rank4}92$\pm$20 & \cellcolor{rank1}9,389 & \cellcolor{rank1}782$\pm$330 \\ \noalign{\color{white}\hrule height 0.3pt}%
Grayrocks & WY & Offsite & \cellcolor{rank0}83 & \cellcolor{rank0}79$\pm$39 & \cellcolor{rank1}9,362 & \cellcolor{rank1}780$\pm$519 \\ \noalign{\color{white}\hrule height 0.3pt}%
Renner Bay & ND & Offsite & \cellcolor{rank1}87 & \cellcolor{rank1}84$\pm$38 & \cellcolor{rank0}9,229 & \cellcolor{rank0}769$\pm$382 \\ \noalign{\color{white}\hrule height 0.3pt}%
Town of Germann & AZ & Onsite & \cellcolor{rank1}92 & \cellcolor{rank4}92$\pm$20 & \cellcolor{rank0}9,167 & \cellcolor{rank0}764$\pm$169 \\
\bottomrule
\end{tabular*}
\caption{By AWARE-US weighted water}\label{tab:top_b}
\end{subtable}

\end{table}

\begin{figure}[!t]
\centering
\begin{subfigure}[b]{0.493\linewidth}
\centering\includegraphics[width=\linewidth]{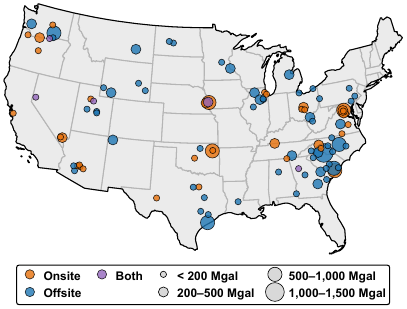}
\caption{The 100 largest by volume}\label{fig:sources_a}
\end{subfigure}\hfill\begin{subfigure}[b]{0.493\linewidth}
\centering\includegraphics[width=\linewidth]{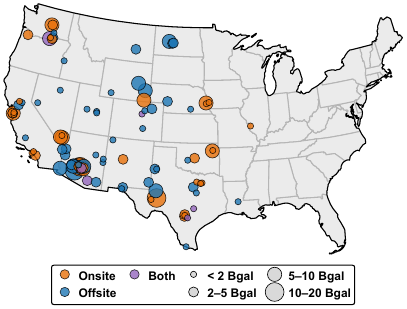}
\caption{The 100 largest weighted by water scarcity}\label{fig:sources_b}
\end{subfigure}
\caption{The 100 source HUC12s with the most water consumption of data centers: (a) by volume and (b) weighted by AWARE-US water scarcity, colored by onsite water, offsite water, or both.}
\label{fig:sources}
\end{figure}

Water consumption is highly uneven across these sources. The annual water consumption of a source spans more than four orders of magnitude (Figure~\ref{fig:bins_a}), and the 55 largest sources (6.4\%) supply half of the fresh water. Offsite sources tend to be larger, with a median of about 22~Mgal compared with about 4~Mgal for onsite sources,
because the water source of a power plant collects the water consumed for all the data centers that the plant supplies in its eGRID subregion. The ten largest sources, five onsite and five offsite, each consume 417 to 1,377~Mgal and together account for about one-fifth of the fresh water (Table~\ref{tab:top}a). Many of the largest sources by volume are in Virginia and the Carolinas, including the cooling-water sources of the Catawba and Harris nuclear plants and the data center hub of Northern Virginia, and others are in the Midwest, Texas, and the Pacific Northwest (Figure~\ref{fig:sources_a}).

\textbf{Water scarcity shifts the hotspots west.} Weighted by the monthly AWARE-US factors, the water consumed for data centers amounts to 406.7~\bgal of stress-weighted consumption. Because the AWARE-US factors approach 100 at many sources in the arid West and stay below 1 at most sources in the humid East, stress-weighted consumption is even more concentrated than the water itself: the 28 largest sources (3.3\%) account for half of it, about half as many as the 55 that supply half of the fresh water (Figure~\ref{fig:bins_stress}). The 100 largest sources by this measure lie mostly in the arid West and the Great Plains, in states such as Arizona, California, Texas, Nebraska, Wyoming, and North Dakota, with almost none in the East (Figure~\ref{fig:sources_b}). Six of the ten largest are in Arizona, where the AWARE-US factors are 92 to 97, close to the cap of 100, and only South Papillion Creek in Nebraska ranks among the ten largest sources by both volume and stress-weighted consumption (Table~\ref{tab:top}). Onsite water is also more exposed to water scarcity than offsite water: it accounts for 43\% of the fresh water but 51\% of the stress-weighted consumption (Table~\ref{tab:overview}). Many data centers are located in water-stressed areas such as the Phoenix metropolitan area, whereas the three largest offsite sources are in the humid Carolinas.

\begin{figure}[!t]
\centering
\begin{subfigure}[b]{0.493\linewidth}
\centering\includegraphics[width=\linewidth]{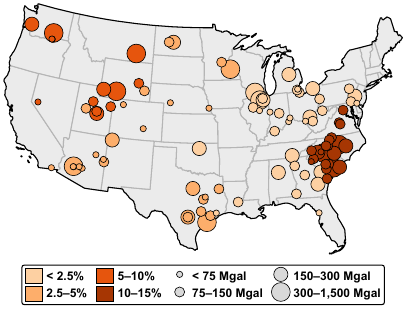}
\caption{Data center electricity ratio}\label{fig:relative_a}
\end{subfigure}\hfill\begin{subfigure}[b]{0.493\linewidth}
\centering\includegraphics[width=\linewidth]{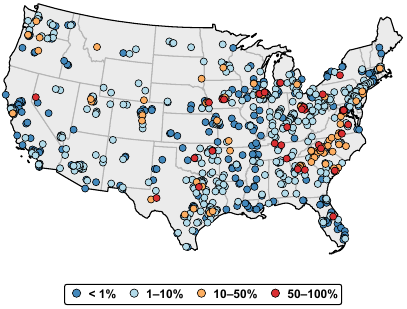}
\caption{Relative consumption}\label{fig:relative_b}
\end{subfigure}
\caption{Data centers at the power plants and at the sources: (a) the 100 plants with the most cooling water for data centers, colored by the data center electricity ratio (a power plant's share of electricity attributed to data centers), and (b) relative consumption at the 854 source HUC12s with reference consumption. }
\label{fig:relative}
\end{figure}

\textbf{Data centers can account for a large share of local water consumption.} At the median source, the water consumed for data centers is only about 1.3\% of the reference consumption of the same HUC12
(Figure~\ref{fig:bins_b}), but the distribution has a long tail. At 106 sources, 87 onsite and 19 offsite, it is at least 10\%. At some onsite sources, including four of the ten largest, data center consumption even exceeds the reference consumption, and relative consumption is capped at 100\% (Table~\ref{tab:top}a). Such HUC12s may have few other public-supply users, and the 2020 USGS estimates may not include the data centers' own consumption.
Sources with high relative consumption are found mainly in data center hubs such as Northern Virginia, central Ohio, Chicago, Omaha--Council Bluffs, Dallas, and Atlanta. In contrast, most sources in the arid West have relative consumption below 10\%, possibly because other uses consume more water there (Figure~\ref{fig:relative_b}). Relative consumption and stress-weighted consumption thus point to different places.

\textbf{Offsite relative consumption is bounded by the data center share of the grid.} At an offsite source, the reference consumption includes the full cooling-water consumption of the power plant, of which data centers are attributed only a share. The relative consumption of an offsite source therefore cannot exceed the share of its plants' monthly generation attributed to data centers. Under average attribution, this data center electricity ratio is the same for all plants in an eGRID subregion in a given month and equals the data center share of the subregion's generation. Among the 100 plants with the most cooling water for data centers, the ratio is 10--15\% in Virginia and the Carolinas, 5--10\% in the Northwest and Mountain states, and below 5\% elsewhere (Figure~\ref{fig:relative_a}). Accordingly, the offsite sources at or above 10\% include the three largest, all in the Carolinas: Lake Wylie (11\%), Lake Moultrie (11\%), and White Oak Creek (12\%). As data centers take a larger share of a subregion's electricity, the relative consumption at its plants' water sources would rise accordingly.

Overall, volume, water scarcity, and the share of local consumption identify different source subwatershed rankings, so no single metric suffices to locate the water impacts of data centers.

\subsection{Temporal Variation of Water Consumption}\label{sec:results_temporal}

\begin{wrapfigure}{R}{0.59\textwidth}
\centering
\begin{subfigure}[b]{0.515\linewidth}
\centering\includegraphics[height=1.5in]{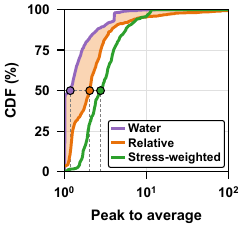}
\caption{Monthly peak-to-average}\label{fig:months_a}
\end{subfigure}\hfill\begin{subfigure}[b]{0.475\linewidth}
\centering\includegraphics[height=1.5in]{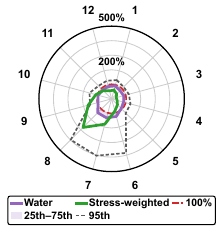}
\caption{Water by month}\label{fig:months_b}
\end{subfigure}
\caption{Monthly water consumption at the 838 source HUC12s with complete monthly reference consumption: (a) peak month over average month of the water consumption and of the stress-weighted consumption, and peak monthly relative consumption over its annual value, and (b) water consumption and stress-weighted consumption by month as a percentage of the average month. In (a), dots mark the medians. In (b), the solid lines are the means over the sources, and for water consumption, the band spans the 25th to 75th percentiles and the dashed line is the 95th percentile, which reaches about 400\% in June to August (Appendix~\ref{app:water}).}
\label{fig:months}
\end{wrapfigure}

We show how the water consumption of data centers at the sources varies across seasons and months. Among the 838 sources with complete monthly reference consumption, the water consumption in the peak month is at least 1.18 times that of the average month at half of the sources, at least 1.65 times at a quarter of them, and at least 3.09 times at a tenth of them (Figure~\ref{fig:months_a}). Relative consumption varies even more. Its peak month is at least 2.04 times its annual value at half of the sources and at least 2.78 times at a quarter of them. Stress-weighted consumption varies the most. Its peak month is at least 2.77 times its average month at half of the sources and at least 3.97 times at a quarter of them.

An annual average hides these peak months (Figure~\ref{fig:months_b}). Averaged over the sources, the water consumption of data centers is 81\% of the average month in February and 135\% in both July and August, because the cooling demand of data centers~\cite{Google_Heatwave_Cooling_DataCenter_ISCA_2026_patel2026prometheus} and of the power plants that supply them~\cite{eia_thermoelectric_cooling_water,eia923,eia860} rises in the hot season. At the 353 sources with offsite water, the peak month is at least 1.56 times the average month at half of the sources, and averaged over these sources, August is 32\% above the average month and February 22\% below it. Of the 509 sources with onsite water, 65 (12.8\%) have a peak month at least twice the average month.

These onsite peaks are potentially underestimated. Because operators do not publicly report their monthly water consumption, we spread the annual onsite water of each facility with an annual WUE below 0.5~L/kWh, which indicates evaporative or adiabatic cooling mainly in hot periods, over June--August, giving it a monthly peak-to-average ratio of about 4, and we spread the onsite water of all other facilities over the year. In both cases, each month receives water in proportion to its number of hours (Appendix~\ref{app:water}). In practice, the onsite water consumption of some hyperscale data centers is even more concentrated~\cite{han2026smallbottle}. For example, one hyperscale operator reports that water-based cooling at its data centers in Northern Virginia ran only 3.3\% of the year in 2025, on the hottest days~\cite{Water_Amazon_Cooling_3point3Percent_Weissman_Closed_Loop_Cooling_2026}. Water used in so few hours implies an hourly peak-to-average ratio of about 30, and likely a monthly ratio above 4 if these hours fall mostly within one or two months.

Water availability also varies seasonally, largely with the timing of precipitation and snowmelt, and can be asynchronous with demand. Without reservoir storage, water conserved in winter typically flows downstream before summer and cannot meet the higher demand of the summer months. The months in which data centers consume the most water are also the months in which water is scarcest. Weighted by the monthly AWARE-US factors, which are highest from July to September, the stress-weighted consumption of data centers, averaged over the sources, is 278\% of its average month in August and 33\% in March, a much wider swing than the 81\% to 135\% of the water itself (Figure~\ref{fig:months_b}). At 635 of the 838 sources (76\%), the stress-weighted consumption peaks between July and September.

Estimates of data center water consumption and the planning of data center water use should therefore account for peak months, not only the annual average. The recent study~\cite{han2026smallbottle} goes further and examines the peak day, which matters for the public water systems that supply most data centers.
\begin{figure}[!t]
\centering
\begin{subfigure}[b]{0.49\linewidth}
\centering\includegraphics[width=\linewidth]{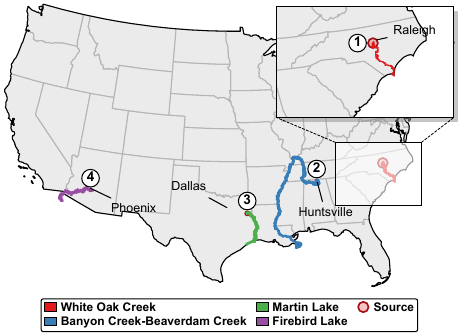}
\caption{Flow paths to the end of the water network}\label{fig:contrast_a}
\end{subfigure}\hfill\begin{subfigure}[b]{0.49\linewidth}
\centering{\fontsize{5.5pt}{6.5pt}\selectfont\setlength{\tabcolsep}{0.8pt}\renewcommand{\arraystretch}{1.4}%
\begin{tabular*}{\linewidth}{@{\extracolsep{\fill}}lll!{\color{white}\vrule width 0.3pt}r!{\color{white}\vrule width 0.3pt}r!{\color{white}\vrule width 0.3pt}r!{\color{white}\vrule width 0.3pt}r@{}}
\toprule
\textbf{Source} & \textbf{State} & \textbf{Type} & \textbf{Mgal} & \textbf{Rel.} & \textbf{HUC12s} & \textbf{Residents} \\
 &  &  &  &  & \textbf{below} & \textbf{below} \\
\midrule
\ding{172} White Oak Creek & NC & Offsite & \cellcolor{rank4}564 & \cellcolor{rank4}12\% & \cellcolor{rank0}24 & \cellcolor{rank3}155,788 \\ \noalign{\color{white}\hrule height 0.3pt}%
\ding{173} Banyon Creek-Beaverdam Creek & AL & Onsite & \cellcolor{rank0}40 & \cellcolor{rank3}6.3\% & \cellcolor{rank4}78 & \cellcolor{rank4}296,876 \\ \noalign{\color{white}\hrule height 0.3pt}%
\ding{174} Martin Lake & TX & Offsite & \cellcolor{rank3}90 & \cellcolor{rank1}2.6\% & \cellcolor{rank3}30 & \cellcolor{rank0}59,489 \\ \noalign{\color{white}\hrule height 0.3pt}%
\ding{175} Firebird Lake & AZ & Onsite & \cellcolor{rank1}43 & \cellcolor{rank0}1.8\% & \cellcolor{rank1}29 & \cellcolor{rank1}147,363 \\
\bottomrule
\end{tabular*}
}

    \caption{The surface water consumption of data centers (Mgal), the relative consumption at the source (Rel.), and the HUC12s and residents downstream of each source.
    White Oak Creek drains to the Atlantic Ocean, Banyon Creek-Beaverdam Creek to the Gulf of Mexico through the Tennessee, Ohio, and Mississippi rivers, Martin Lake to the Gulf of Mexico through the Sabine River, and Firebird Lake to the Gulf of California through the Gila and Colorado rivers}\label{fig:contrast_b}
\end{subfigure}
\caption{Four sources of data center water and their flow paths to the end of the water network.}\label{fig:contrast}
\end{figure}

\subsection{Impacts on Downstream Subwatersheds}\label{sec:results_downstream}

The surface water consumed at a source reduces the streamflow of every HUC12 below it, so the impact of data centers extends from the sources to the downstream HUC12s connected to them. We first show where the impact reaches along the flow paths and then how it varies across months and years.

\textbf{The downstream impact differs from source to source.} The water of the 762 surface sources flows through 3,849 downstream HUC12s, home to 42.2 million residents (Table~\ref{tab:overview}). The flow path below a source has a median of 26.0 HUC12s and 327,222 residents, and some sources reach much farther (Figure~\ref{fig:contrast}). The water of a source on the Bighorn River in Montana flows through 276 HUC12s to the Gulf of Mexico. Below a source on the Mohawk River in New York, the flow path reaches the Atlantic Ocean through the Hudson River, and its HUC12s are home to 4.58 million residents. Figure~\ref{fig:contrast_b} lists four sources, two in the East and two farther west. White Oak Creek in North Carolina supplies cooling water to the Harris nuclear plant, and data centers consume 564~\mgal of surface water there. Its water reaches the Atlantic Ocean after 24 HUC12s, home to about 156,000 residents, and with the streamflow of August 2011, the streamflow reduction reaches 40.4\% in Buckhorn Creek just below it.

\begin{figure}[!t]
\centering
\begin{subfigure}[b]{0.49\linewidth}
\centering\includegraphics[width=\linewidth]{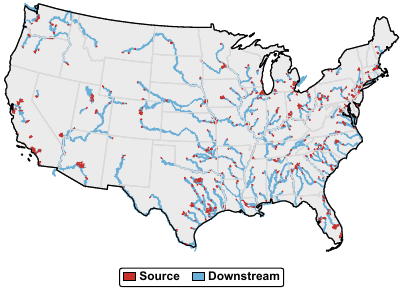}
\caption{Sources and downstream HUC12s }\label{fig:streamflow_maps_a}
\end{subfigure}\hfill\begin{subfigure}[b]{0.49\linewidth}
\centering\includegraphics[width=\linewidth]{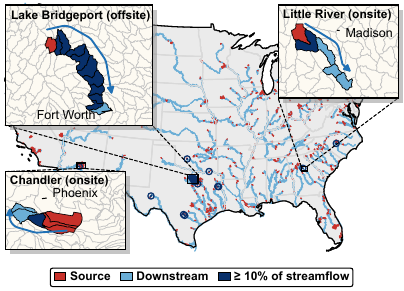}
\caption{At least 10\% in August 2011}\label{fig:streamflow_maps_b}
\end{subfigure}
\caption{Where the surface water of data centers flows: (a) the 762 sources of fresh surface water and the downstream HUC12s that their water consumption impacts and (b) the 21 downstream HUC12s at or above 10\% of the streamflow in August (2011), with one offsite flow path, below Lake Bridgeport (Texas), and two onsite flow paths, below Chandler (Arizona) and on the Little River (Georgia), enlarged.}
\label{fig:streamflow_maps}
\end{figure}

\begin{figure}[!t]
\centering
\begin{subfigure}[b]{0.381\linewidth}
\centering\includegraphics[width=\linewidth]{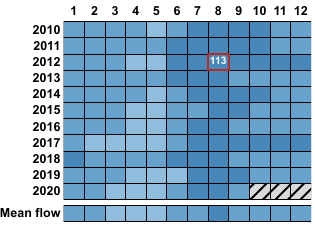}
\caption{At least 1\% of streamflow}\label{fig:downstream_streamflow_months_a}
\end{subfigure}\hfill\begin{subfigure}[b]{0.308\linewidth}
\centering\includegraphics[width=\linewidth]{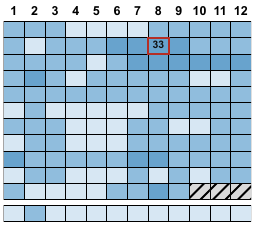}
\caption{At least 5\%}\label{fig:downstream_streamflow_months_b}
\end{subfigure}\hfill\begin{subfigure}[b]{0.308\linewidth}
\centering\includegraphics[width=\linewidth]{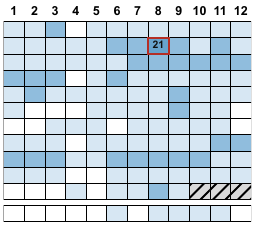}
\caption{At least 10\%}\label{fig:downstream_streamflow_months_c}
\end{subfigure}
\par\smallskip\includegraphics[width=0.998\linewidth]{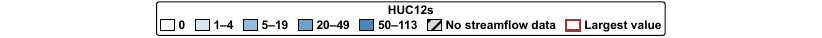}
\par\medskip
\begin{subfigure}[b]{0.381\linewidth}
\centering\includegraphics[width=\linewidth]{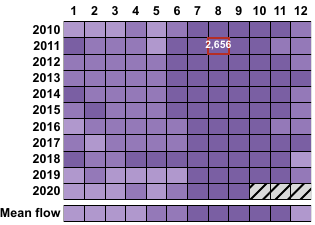}
\caption{Residents, at least 1\%}\label{fig:downstream_streamflow_months_d}
\end{subfigure}\hfill\begin{subfigure}[b]{0.308\linewidth}
\centering\includegraphics[width=\linewidth]{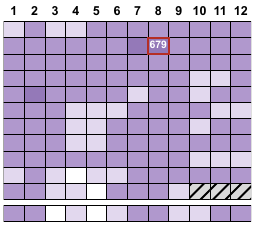}
\caption{Residents, at least 5\%}\label{fig:downstream_streamflow_months_e}
\end{subfigure}\hfill\begin{subfigure}[b]{0.308\linewidth}
\centering\includegraphics[width=\linewidth]{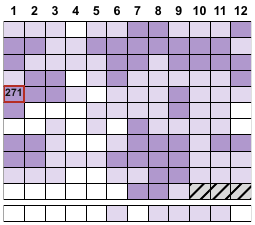}
\caption{Residents, at least 10\%}\label{fig:downstream_streamflow_months_f}
\end{subfigure}
\par\smallskip\includegraphics[width=0.998\linewidth]{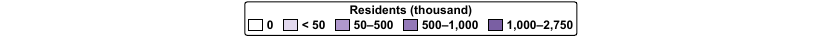}
\caption{Downstream HUC12s where the upstream water consumption of data centers reaches 1\%, 5\%, and 10\% of the streamflow, by month of 2010--2020 and for the 11-year mean: (a)--(c) number of HUC12s and (d)--(f) their residents (2020 Census, thousand). Each cell counts the HUC12s and residents of one month on its own, so cells do not add up across months. The frame marks the largest value. The August 2011 cells of (c) and (f), 21 HUC12s and 192 thousand residents, are the worst August of Table~\ref{tab:overview}. The `Mean flow' row compares the water of each month of 2024 with the 11-year mean streamflow of that calendar month, which differs from averaging the 11 yearly cells of the month (Table~\ref{tab:overview}).}\label{fig:downstream_streamflow_months}
\end{figure}

For the Huntsville and Chandler examples below, we assign onsite consumption to the HUC12 containing each facility, consistent with USGS accounting by place of use, and trace the downstream paths from those HUC12s.
In Banyon Creek-Beaverdam Creek near Huntsville, Alabama, data centers consume 40~\mgal onsite, and about 297,000 residents live in the 78 HUC12s below it, down the Tennessee, Ohio, and Mississippi rivers to the Gulf of Mexico. With the streamflow of August 2011, the streamflow reduction reaches 2.4\% in Lower Brier Fork Flint River just below it. At Martin Lake in Texas, the power plant of the same name consumes only 90~\mgal of cooling water for data centers, yet the streamflow reduction reaches 24.8\% in Martin Creek below it in August 2011. In Firebird Lake in Chandler, Arizona, data centers consume 43~\mgal onsite. With two neighboring sources in Chandler, the streamflow reduction reaches 14.1\% at South Mountain below it in August 2011. The water consumption of a source alone therefore does not show its downstream impact, which needs to be assessed source by source.

\textbf{The downstream impact varies across months and years.} The impact of a source on the HUC12s below it depends on the streamflow of the month. The streamflow reduction, the surface water consumed upstream for data centers divided by the streamflow of the month, describes the pressure that this water consumption places on each downstream HUC12.

The USGS water budget that we use provides HUC12-level streamflow estimates for water years 2010--2020 (October 2009 to September 2020)~\cite{miller2024waterbudget}, so we cannot compare the data center water consumption of 2024 with the streamflow that actually occurred in 2024. Instead, we use each of these 11 years as a reference scenario for the streamflow of 2024: we compare the surface water consumed for data centers in each month of 2024 with the streamflow of the same calendar month in each year (Appendix~\ref{app:downstream}). Because these years range from wet to dry, the results show how the same consumption would weigh on downstream streamflow under different hydrological conditions. This perspective is particularly relevant because extreme weather is becoming more frequent~\cite{ipcc2021spm, Google_Heatwave_Cooling_DataCenter_ISCA_2026_patel2026prometheus}, which may bring more droughts and water shortages. In that case, the drier historical years may become more representative of future conditions.

With the water consumption of 2024 held fixed, this pressure varies widely with the month and the year of the streamflow (Figure~\ref{fig:downstream_streamflow_months}). With the streamflow of 2011, the streamflow reduction reaches 10\% at three or four downstream HUC12s in each month from January to May and at 21 in August, home to about 192,000 residents (based on the 2020 Census). In contrast, only two downstream HUC12s reach 10\% with the streamflow of August 2015, 2016, or 2019. In August 2011, when much of Texas and Oklahoma was in severe drought~\cite{usdm20110830}, the streamflow reduction remains high along some flow paths and falls quickly along others (Figure~\ref{fig:streamflow_maps}). Below Lake Bridgeport in Texas, it is 11.5\% to 44.8\% in each of the nine HUC12s down to Fort Worth. Below Firebird Lake in Chandler, Arizona, it falls to 0.3\% after the water joins the Gila River. On the Little River in Georgia, it reaches 10.5\%.

\textbf{A typical month underestimates this pressure.} Counted in each of the 11 Augusts of 2010--2020 and then averaged, 6.0 downstream HUC12s, home to about 61,000 residents, reach 10\% (Table~\ref{tab:overview}). With a typical August built from the mean streamflow of the 11 years, only 2 HUC12s reach 10\% (Figure~\ref{fig:downstream_streamflow_months}).

Assessing the downstream impact of data centers therefore requires following the flow path of each source and the actual streamflow of each month and year, which together describe the pressure on the HUC12s downstream. As climate change makes extreme weather more frequent~\cite{Google_Heatwave_Cooling_DataCenter_ISCA_2026_patel2026prometheus}, such assessments need to be made case by case and cannot rely on average or typical conditions alone.

\section{Recommendations}\label{sec:recommendations}

Our results show that data center water consumption is concentrated in a small number of source subwatersheds, affects subwatersheds downstream, and varies from month to month. Based on these findings, we offer three recommendations.

\textbf{Recommendation 1: Subwatershed-level and monthly water reporting.} Data center water consumption is commonly reported as annual totals for a company, region, or country, which cannot reveal which subwatersheds supply the water or when it is consumed. Moreover, such reporting typically covers only onsite water, omitting the offsite water consumed at power plants.
Because water is a localized and seasonal resource that flows downstream through its own stream network, we recommend that data center water consumption be reported by source subwatershed and by month, covering both onsite water and the offsite water consumed at the power plants that supply the data centers' electricity.
To reflect local water scarcity, reporting should also include stress-weighted consumption, using monthly water stress factors such as those of AWARE-US~\cite{lee2019awareus}.

\textbf{Recommendation 2: Downstream impact assessment for siting and operation.} The effects of data center water consumption extend well beyond the source subwatersheds: in our analysis, the flow reductions from sources reach 3,849 downstream subwatersheds home to approximately 42.2 million residents. We therefore recommend that decisions on data center siting and electricity sourcing include an assessment of water stress in the source subwatersheds and of the downstream communities they may affect. Likewise, new wind and solar projects should be sited in places where they reduce reliance on water-consuming power plants in stressed subwatersheds, and flexible workloads may be shifted away from these subwatersheds during low-flow months.

\textbf{Recommendation 3: Place- and time-matched water-positive commitments.} Technology companies have increasingly committed to becoming water positive, replenishing more water than they consume~\cite{han2026smallbottle}, but such commitments are typically accounted for annually and at the basin level.
Much as carbon-free energy procurement has been moving from annual to hourly matching~\cite{Google_CarbonAwareComputing_PowerSystems_2023_9770383}, we recommend that water-positive commitments target the source subwatersheds of both onsite and offsite water, prioritizing the months and places where water stress is highest.

\section{Conclusion}\label{sec:conclusion}

In this paper, we trace the onsite and offsite water consumption of 1,451 U.S.\ data centers to their source HUC12 subwatersheds, month by month, and follow the resulting streamflow reduction downstream through the USGS surface water network. Our estimate of their water consumption in 2024 is 37.94~Bgal, including 15.17~Bgal onsite and 22.77~Bgal of cooling water offsite at power plants. Although this water is modest in national totals, its fresh portion is drawn from only 857 of the 86,733 HUC12 subwatersheds, with 55 of them supplying half of it. Its consumption peaks in July and August, and its surface water consumption can have various impacts on the streamflow of 3,849 downstream subwatersheds, home to 42.2 million residents. Under drought streamflow, such as that of August 2011, the streamflow reduction would reach at least 10\% in 21 of these subwatersheds.

These results show that national and annual totals cannot reveal where its impacts arise. The same volume of water can weigh heavily on one subwatershed and barely register in another, depending on local water scarcity, other water uses, the flow path downstream, and the streamflow of the month. Moreover, because water does not follow electricity or carbon, decisions that reduce the electricity or carbon footprint of data centers do not necessarily reduce their water impacts. Assessing and managing data center water consumption therefore requires subwatershed-level and monthly accounting of both onsite and offsite water, which our recommendations in Section~\ref{sec:recommendations} aim to support.

\textbf{Limitations.} Our analysis is subject to several data gaps. Site-level electricity and water consumption are publicly reported annually for a small fraction of data centers; monthly cooling-water records cover only the thermoelectric plants that report to EIA; and the most recent HUC12-level water-use and streamflow estimates from USGS are for water year 2020. For the large-scale analysis, we also rely on simplifying assumptions, including an average utilization of 50\% of facility power capacity, the average attribution of electricity within eGRID subregions, the monthly allocation of annual onsite water, and the assignment of onsite water to the subwatershed of each data center consistent with the USGS allocation of public supply consumption. We also route only surface water downstream and leave groundwater impacts to future work. Our results should therefore be interpreted as a first-order assessment of the spatial and temporal patterns of U.S.\ data center water consumption and its downstream reach, rather than as precise measurements for individual facilities.

\textbf{Future work.} Improved public reporting of site-level and monthly data center electricity and water consumption, documentation of the water sources of utilities that serve data centers, more complete power plant cooling-water records, and more frequent updates of HUC12-level water-use and streamflow data would improve the accuracy of such assessments and allow the water impacts of new data centers to be evaluated before they are built. Our approach can also be extended to data centers outside the U.S. using datasets such as ECRINS in Europe and HydroBASINS globally.

\FloatBarrier
\bibliographystyle{ACM-Reference-Format}
\bibliography{references}

\newpage
\appendix
\section*{Appendix}

\section{National Comparisons}\label{app:national}

\subsection{National Comparisons of LBNL's Estimates}\label{app:lbnl_share}

In Section~\ref{sec:intro}, we compare LBNL's estimates of U.S.\ data center water consumption in 2023~\cite{shehabi2024us} with national water consumption in two ways. LBNL estimates about 66 billion liters (17.4~Bgal) of onsite water consumption and about 800 billion liters (211.3~Bgal) of offsite water consumption, including evaporation from hydropower reservoirs.

\textbf{Onsite water and public supply.} Data centers draw their onsite water primarily from public water systems~\cite{han2026smallbottle}, so we compare LBNL's onsite estimate with public-supply consumption. The 17.4~Bgal, or 47.8~Mgal/d, is 1.1\% of the 4,219~Mgal/d consumed by public supply in the contiguous U.S., averaged over water years 2010--2020~\cite{Water_US_Public_WaterAnalysis_USGS_Report_2025_Medalie2025}. USGS does not estimate public-supply consumption by state, so we estimate it in two ways. First, we apply the national consumptive fraction of public supply, 11.9\% (4,219 of 35,400~Mgal/d of withdrawals)~\cite{Water_US_Public_WaterAnalysis_USGS_Report_2025_Medalie2025}, to each state's public-supply withdrawals in 2015, the most recent year with state-level estimates~\cite{dieter2018estimated}. Second, we apply the national per-capita consumption of the population served by public supply, 15.23~gallons per day, to each state's population served in 2015~\cite{dieter2018estimated}. Connecticut, a state of 3.6 million people, is the most populous state whose estimated public-supply consumption is below 47.8~Mgal/d under both methods: 28.6~Mgal/d by the first (240~Mgal/d of withdrawals times 11.9\%) and 41.6~Mgal/d by the second (2.73 million people served times 15.23~gallons per day). Because Connecticut is humid and its outdoor water use is relatively low, its actual consumptive fraction is likely below the national average, so these estimates are likely conservative.

\textbf{Total water consumption with hydropower.} LBNL's offsite estimate includes evaporation from hydropower reservoirs, whereas the USGS consumption estimates for crop irrigation, public supply, and thermoelectric power do not~\cite{Water_US_Public_WaterAnalysis_USGS_Report_2025_Medalie2025}. For a consistent comparison, we add hydropower to the U.S.\ total using LBNL's U.S.\ average water consumption factor of electricity, $e_{\mathrm{US}} = 4.35$~L/kWh, which covers both thermoelectric cooling and hydropower reservoir evaporation~\cite{shehabi2024us}:
\begin{equation}\label{eq:lbnl_share}
s_{\mathrm{LBNL}} = \frac{W^{\mathrm{LBNL}}_{\mathrm{on}} + W^{\mathrm{LBNL}}_{\mathrm{off}}}{C_{\mathrm{irr}} + C_{\mathrm{ps}} + e_{\mathrm{US}}\,G_{\mathrm{US}}}.
\end{equation}
In the numerator, LBNL's onsite and offsite estimates, $W^{\mathrm{LBNL}}_{\mathrm{on}} \approx$~17.4~Bgal and $W^{\mathrm{LBNL}}_{\mathrm{off}} = 211.3$~Bgal, sum to about 229~Bgal per year, or 627~Mgal/d. In the denominator, $C_{\mathrm{irr}} = 75{,}698$~Mgal/d and $C_{\mathrm{ps}} = 4{,}219$~Mgal/d are the USGS consumption for crop irrigation and public supply~\cite{Water_US_Public_WaterAnalysis_USGS_Report_2025_Medalie2025}. To match the year of LBNL's estimate, the term $e_{\mathrm{US}}\,G_{\mathrm{US}}$ replaces the USGS thermoelectric consumption of 2,904~Mgal/d with the water implied by LBNL's factor for the $G_{\mathrm{US}} = 4{,}178$~TWh of U.S.\ utility-scale net electricity generation in 2023~\cite{eia_faq_generation_2023}: $4.35~\mathrm{L/kWh} \times 4{,}178~\mathrm{TWh} = 18.2$~trillion liters, or about 4.80 trillion gallons per year (13,154~Mgal/d). This exceeds the USGS thermoelectric consumption by about 10,250~Mgal/d. The U.S.\ total is then $75{,}698 + 4{,}219 + 13{,}154 = 93{,}071$~Mgal/d, and LBNL's combined estimate is about 0.7\% of it ($627 / 93{,}071 = 0.67\%$).

\subsection{National Share of Data Center Water Consumption with Hydropower}\label{app:hydro_share}

Our offsite water counts only the cooling water of thermoelectric plants that report it to EIA~\cite{eia923}. This is consistent with the U.S.\ total that we compare it with, which combines the USGS consumption estimates for crop irrigation and public supply~\cite{Water_US_Public_WaterAnalysis_USGS_Report_2025_Medalie2025} with the cooling water that thermoelectric plants report to EIA for 2024~\cite{eia923}, none of which includes evaporation from hydropower reservoirs. On this basis, the 34.51~Bgal of fresh water consumed for the data centers in our sample is about 0.12\% of the U.S.\ total (Table~\ref{tab:overview}). LBNL's estimate of offsite water, in contrast, includes hydropower~\cite{shehabi2024us}. In this subsection, we estimate the national share of data center water consumption when hydropower is included consistently in both the data center consumption and the U.S.\ total.

\textbf{Method.} We use LBNL's water consumption factors of electricity, which cover both thermoelectric cooling and hydropower reservoir evaporation, for both the data centers and the U.S.\ total:
\begin{equation}\label{eq:hydro_share}
s = \frac{W_{\mathrm{on}} + e_{\mathrm{DC}}\,E_{\mathrm{DC}}}{C_{\mathrm{irr}} + C_{\mathrm{ps}} + e_{\mathrm{US}}\,G_{\mathrm{US}}},
\end{equation}
where $W_{\mathrm{on}} = 14.70$~Bgal is the onsite fresh water of the data centers in our sample, $E_{\mathrm{DC}} = 128.1$~TWh is their electricity, and $e_{\mathrm{DC}} = 4.52$~L/kWh is LBNL's average water consumption factor of electricity for U.S.\ data center locations~\cite{shehabi2024us}. In the denominator, $C_{\mathrm{irr}}$ and $C_{\mathrm{ps}}$ are the USGS consumption for crop irrigation and public supply, averaged over water years 2010--2020 (75,698 and 4,219~Mgal/d)~\cite{Water_US_Public_WaterAnalysis_USGS_Report_2025_Medalie2025}. The term $e_{\mathrm{US}}\,G_{\mathrm{US}}$ replaces the USGS thermoelectric consumption with the water implied by LBNL's U.S.\ average factor, $e_{\mathrm{US}} = 4.35$~L/kWh~\cite{shehabi2024us}, for the $G_{\mathrm{US}} = 4{,}308.6$~TWh of U.S.\ net electricity generation in 2024, the year of our analysis~\cite{eia_electricity_profile_2024}.

\textbf{Result.} The electricity term $e_{\mathrm{US}}\,G_{\mathrm{US}}$, about 13,565~Mgal/d, exceeds the USGS thermoelectric consumption of 2,904~Mgal/d by about 10,660~Mgal/d. The offsite water of the data centers is then 153.0~Bgal, their total water consumption 167.7~Bgal (459~Mgal/d), and the U.S.\ total 93,482~Mgal/d, giving a share of about 0.5\% (0.49\%).

\textbf{Year of the factor.} LBNL's data center factor is for 2023, whereas our analysis is for 2024. This difference in year has little effect on the factor for three reasons. First, our sample consists only of the facilities that were operating before January 1, 2024, and facilities that opened during 2024 are excluded (Section~\ref{sec:methodology}). The locations of the data centers in our sample are thus those of data centers that already operated in 2023. Second, the generation mix that determines the factor changed little between the two years: hydropower, which accounts for most of the water in LBNL's factor, supplied 5.7\% of U.S.\ utility-scale net generation in 2023 (240 of 4,178~TWh)~\cite{eia_faq_generation_2023} and 5.6\% in 2024 (242.9 of 4,308.6~TWh)~\cite{eia_epa_table1_1}. Third, the result is insensitive to the choice of factor: using LBNL's U.S.\ average factor of 4.35~L/kWh for the data centers as well gives a share of 0.47\%.

With or without hydropower (0.49\% and 0.12\%, respectively), the data centers in our sample therefore account for less than 1\% of U.S.\ water consumption, the same order of magnitude as their shares of U.S.\ end-use energy consumption (0.58\%) and gross greenhouse gas emissions (0.64\%).

\section{Electricity and Water Consumption}\label{app:method}

To trace the water of a data center facility from the data center facility to its sources and downstream, we answer five questions in turn: how much electricity the data center facility uses, which power plants generate this electricity, how much water those plants consume to generate it, where that water is taken, and which subwatersheds downstream it affects. Onsite water follows a shorter path: we estimate how much water the data center facility itself consumes and place it in the subwatershed of the data center facility. Table~\ref{tab:data} lists the data, and this section and Appendix~\ref{app:network} describe the details.

\begin{table}[h]
\caption{Data used in our analysis.}\label{tab:data}
\resizebox{\linewidth}{!}{%
\begin{tabular}{@{}lll@{}}
\toprule
Data & Source & What we use it for \\
\midrule
Data center facilities & Aterio~\cite{aterio_datacenters} & 1,451 facilities operating before 2024: capacity, location, and electric utility \\
Grid & EPA eGRID2023~\cite{egrid2023}, Power Profiler~\cite{epa_powerprofiler} & The grid subregion of each data center facility and power plant \\
Power plants and offsite water & EIA-923, EIA-860, 2024~\cite{eia923,eia860}; permits and plant documents & Monthly generation, fuel, and cooling water of each plant \\
Onsite water & Operator reports, 2024~\cite{Google_SustainabilityReport_2025,meta2025environmentaldata,ironmountain2024,han2026smallbottle} & Onsite water of each data center facility \\
Water network & USGS WBD, 2020~\cite{usgs_wbd,usgs_iwaa2025} & HUC12s and their downstream links \\
Water use & USGS, 2020~\cite{usgs_wateruse2020} & Public-supply and irrigation consumption of each HUC12 \\
Water scarcity & AWARE-US~\cite{lee2019awareus} & Monthly scarcity factor of each county \\
Streamflow & USGS NWAA, 2009--2020~\cite{miller2024waterbudget} & Monthly streamflow of each HUC12 \\
Residents & 2020 Census~\cite{census2020} & Residents of each HUC12 \\
\bottomrule
\end{tabular}}
\end{table}

\subsection{Data Center Facilities and Their Electricity}\label{app:dc}

\textbf{Data center facilities.} We start from the inventory of data center facilities. We study the 1,451 facilities of the Aterio inventory~\cite{aterio_datacenters} that were operating in the contiguous U.S.\ before January~1, 2024. For each facility, the inventory gives its facility-level power capacity, coordinates, ZIP code, opening date, and, where known, its electric utility, which we use to find the power plants that supply it. In 18 records at 7 locations, the coordinates and the capacity are the same as in another record. The commercial inventory does not disclose whether such records describe one facility or several. As it lists them as different buildings, we keep each record as a separate facility. If each of the 7 locations were a single facility, the estimated electricity and onsite water would be only about 1\% lower, which shows that our estimate is reasonable. Our total electricity for the 1,451 facilities, 128.1~TWh in 2024, is comparable in scale with LBNL's estimate of about 176~TWh for all U.S.\ data center facilities in 2023~\cite{shehabi2024us}. We do not share the commercial inventory for licensing reasons.

\begin{figure}[!t]
\centering
\begin{subfigure}[b]{0.49\linewidth}
\includegraphics[width=\linewidth]{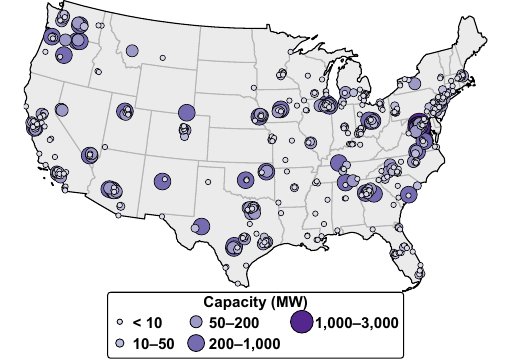}
\caption{Data center facilities}
\end{subfigure}\hfill\begin{subfigure}[b]{0.49\linewidth}
\includegraphics[width=\linewidth]{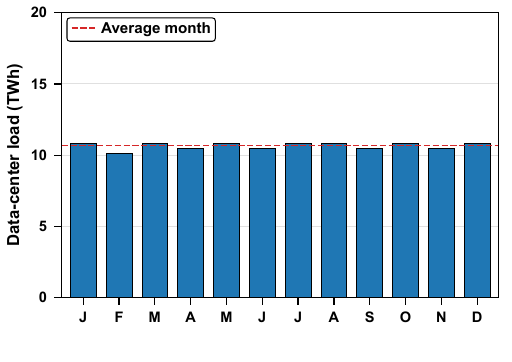}
\caption{Load by month}
\end{subfigure}
\caption{(a) The 516 HUC12s with the 1,451 data center facilities operating before 2024, sized and shaded by the total capacity of their facilities, and (b) their monthly load in 2024 at 50\% of capacity, 128.1~TWh in all and 10.7~TWh in an average month (dashed line).}
\label{fig:app_load}
\end{figure}

\begin{figure}[!htbp]
\centering
\begin{subfigure}[b]{0.325\linewidth}
\centering\includegraphics[width=\linewidth]{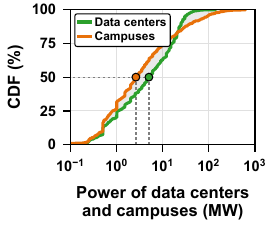}
\caption{Per-facility/-campus power}\label{fig:bins_power}
\end{subfigure}\hfill\begin{subfigure}[b]{0.325\linewidth}
\centering\includegraphics[width=\linewidth]{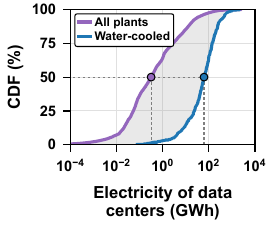}
\caption{Electricity attributed to plants}\label{fig:bins_c}
\end{subfigure}\hfill\begin{subfigure}[b]{0.325\linewidth}
\centering\includegraphics[width=\linewidth]{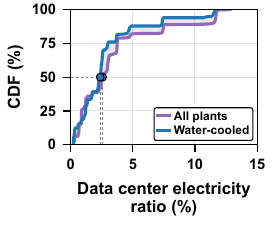}
\caption{Ratio at each plant}\label{fig:bins_d}
\end{subfigure}
\caption{CDFs of data center facilities and the power plants that generate their electricity: (a) power of the 1,451 data center facilities at 50\% of their capacity and of their 832 campuses, the data center facilities of one operator in one city, (b) electricity of data center facilities attributed to each of the 10,938 plants, and (c) data center electricity ratio attributed to each plant. Dots mark the medians. The axis of (a) starts at 0.1~MW, below which lie 7 data center facilities and 7 campuses. Of the 832 campuses, 616 are single data center facilities, and the 36 campuses of at least 100~MW, with 330 data center facilities, hold 48\% of the power of the data center facilities.}
\label{fig:app_power}
\end{figure}

\textbf{Electricity.} We then estimate how much electricity each facility uses. In the absence of facility-level data, we assume conservatively that each data center facility operates at an average utilization of $\mu=50\%$ of its power capacity. This assumption is reasonable for a large-scale analysis: it is consistent with the nation-level utilization set by LBNL~\cite{shehabi2024us} and lies at the lower end of the range adopted in other recent studies~\cite{DataCenter_Carbon_Electricity_Harvard_FrancescaDominici_NatureSustainability_2026_guidi2026assessing,Sustainability_AI_FengqiYou_Cornell_Nature_Sustainability_2025_xiao2025environmental}. The electricity of a facility in a month is thus its capacity times 50\% times the hours of the month. Together, the 1,451 facilities have 29.2~GW of capacity and use an estimated 128.1~\twh over the year (Figure~\ref{fig:app_load}). Figure~\ref{fig:bins_power} shows the power of each facility and of each campus.

\subsection{From Data Center Facilities to Power Plants}\label{app:plants}

\textbf{eGRID subregions.} To know which power plants supply each data center facility, we put each data center facility and each power plant in one of the eGRID subregions~\cite{egrid2023}, the regions in which EPA groups power plants with the customers they serve. For a data center facility, we use EPA's Power Profiler~\cite{epa_powerprofiler}, which gives the subregion for each pair of a ZIP code and the EIA identifier of an electric utility, because near the boundaries of subregions the subregion that serves a facility depends on its utility. Power Profiler gives a single subregion for 1,264 of the 1,451 data center facilities. For the other 187, it gives no subregion, and we place them by their coordinates, in the subregion that contains them. If we placed the 1,264 data center facilities of Power Profiler by their coordinates instead, 1,261 of them would fall in the same subregion, which shows that placing the other 187 by their coordinates is reasonable. For a power plant, we use the subregion to which eGRID assigns it, that is, the subregion it supplies, which places 10,194 of the 10,938 plants that supply data center facilities. For the other 744, which eGRID does not list, we place them by their coordinates in EIA-860~\cite{eia860}, in the subregion that contains them. We leave out the 43 plants that have no coordinates or lie outside the subregions. They generated only 0.006\% of the electricity of U.S.\ power plants in 2024, so our plants cover essentially all generation. The data center facilities lie in 21 subregions.

\textbf{Electricity of the power plants.} We then find which power plants generate the electricity of each data center facility. EPA draws the eGRID subregions so that little electricity flows between them, and the electricity used in a subregion comes mostly from the plants in it~\cite{egrid2023}. We therefore share the electricity of a data center facility only among the plants of its subregion, in proportion to how much each plant generates in the month: if a data center facility uses $d_m$ of electricity in month $m$, plant $i$ generates $g_{im}$, and all plants of its subregion $r$ together generate $G_{rm}$, plant $i$ generates $E_{im}^{\mathrm{DC}}=d_m\frac{g_{im}}{G_{rm}}$ of the electricity of the data center facility. For example, a plant that generates 10\% of the electricity of its subregion in a month supplies 10\% of the electricity of the data center facility in that month. Adding up the data center facilities of a subregion gives the electricity that each plant generates for all of them. The generation of each plant comes from EIA-923~\cite{eia923}. We count the plants of utilities and independent power producers, including their combined heat and power plants, of every technology, in each month in which their net generation is greater than zero. We leave out plants of factories and businesses that generate mainly for their own use, 3.5\% of the electricity generated in the contiguous U.S.\ in 2024, and storage such as batteries and pumped hydro, which returns electricity drawn from the grid. In the 21 subregions where the data center facilities lie, 10,938 plants generate electricity for them. Figures~\ref{fig:bins_c} and~\ref{fig:bins_d} show the electricity of data center facilities at each plant and its share of the plant's generation.

\textbf{Scope 2 carbon emissions.} We estimate the location-based Scope~2 CO$_2$ emissions of the data center facilities~\cite{ghg2015scope2}. For each plant and month, we multiply the fuel that the plant burns to generate electricity, as reported in EIA-923~\cite{eia923}, by the CO$_2$ emission factor of the fuel~\cite{epa_ghg_hub2025}. As in eGRID~\cite{egrid2023}, biomass counts as carbon neutral, and plants that burn no fuel, such as nuclear, hydro, wind, and solar plants, emit no CO$_2$. Each plant's emissions are then shared in the same way as its electricity: a data center facility that uses 1\% of a plant's generation in a month is assigned 1\% of the plant's CO$_2$ emissions in that month, and its Scope~2 emissions add up these shares over the plants of its subregion.
In total, the 128.1~TWh of the data center facilities in 2024 is associated with 39.6~Mt of CO$_2$, or 0.31~t per MWh, emitted by 2,100 plants.

\subsection{Water Consumption}\label{app:water}

\textbf{Cooling water of the power plants.} To estimate offsite water, we first find how much cooling water each plant consumes and what kind of water it is. EIA-923 reports the monthly water consumption of the cooling systems of thermoelectric plants, mainly those with at least 100~MW of steam-electric capacity, nuclear and combined-cycle plants included~\cite{eia923}, and EIA-860 describes the cooling equipment and its water sources~\cite{eia860}. We join the two by plant and cooling-system identifiers and keep the reported months. EIA-860 gives each cooling system both a water type, such as fresh, saline, brackish, or reclaimed water, and a water source, such as surface water, groundwater, or another source such as a municipal supply. Combining the two, each cooling record falls in one of six classes: fresh surface water, fresh groundwater, fresh water from another source, saline or brackish water, reclaimed water, or other water. A cooling record that EIA-860 does not list takes the codes of its plant when all cooling systems of the plant have the same codes. We also correct a small number of documented errors: records that repeat the water of another record of the same plant are counted once (two plants), and where the water source that EIA-860 names or that plant documents describe contradicts the coded water type, we follow the source (seven plants). These corrections concern about 2\% of the offsite water. Of the 10,938 plants that supply data center facilities, 700 have cooling-water records. In the months they supply data center facilities, 501 of them report consumption above zero, 83 report zero, and 116 leave the consumption blank, which we treat as missing. We count only cooling water and leave out evaporation from hydropower reservoirs.

\begin{figure}[!htbp]
\centering
\begin{subfigure}[b]{0.49\linewidth}
\includegraphics[width=\linewidth]{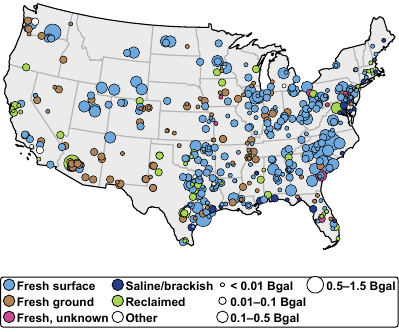}
\caption{Offsite water by plant}
\end{subfigure}\hfill\begin{subfigure}[b]{0.49\linewidth}
\includegraphics[width=\linewidth]{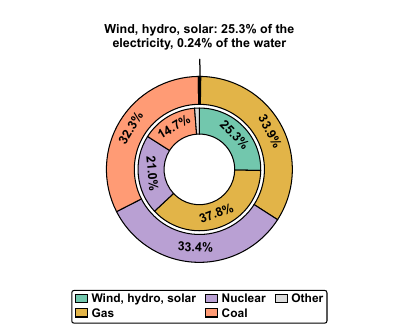}
\caption{Electricity (inner) and water (outer)}
\end{subfigure}
\caption{(a) Offsite water of the 501 plants that consume water for data center facilities, 22.77~Bgal, by water type, with circle sizes in four classes of annual water. (b) By technology, the inner ring shows the electricity attributed to data center facilities, 128.1~TWh, and the outer ring the cooling water consumed to generate it, 22.77~Bgal. The water of a plant with several technologies is divided by their shares of the plant's generation.}
\label{fig:app_plants}
\end{figure}

\begin{figure}[!htbp]
\centering
\begin{subfigure}[b]{0.325\linewidth}
\centering\includegraphics[width=\linewidth]{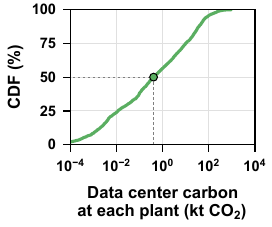}
\caption{Carbon at each plant}\label{fig:cdf_carbon}
\end{subfigure}\hfill\begin{subfigure}[b]{0.325\linewidth}
\centering\includegraphics[width=\linewidth]{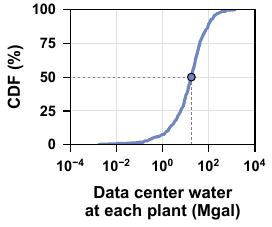}
\caption{Water at each plant}\label{fig:cdf_water}
\end{subfigure}\hfill\begin{subfigure}[b]{0.325\linewidth}
\centering\includegraphics[width=\linewidth]{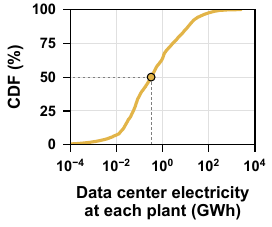}
\caption{Electricity at each plant}\label{fig:cdf_electricity}
\end{subfigure}
\caption{CDF of the (a) carbon emissions, (b) water consumption, and (c) electricity attributed to data center facilities at each plant, over the 2,100 plants that emit CO$_2$, the 501 plants that consume cooling water, and the 10,938 plants that generate electricity for data center facilities. Dots mark the medians: 0.40~kt CO$_2$, 17.5~Mgal, and 0.31~GWh.}
\label{fig:app_cdf}
\end{figure}

\textbf{Offsite water (Scope 2).} Each plant's cooling water is then shared in the same way as its electricity: a data center facility that uses 1\% of a plant's generation in a month is assigned 1\% of the plant's cooling-water consumption in that month, that is, $W_{im}^{\mathrm{DC}}=\frac{d_m}{G_{rm}}C_{im}$ for the cooling-water consumption $C_{im}$ of plant $i$ in month $m$. Each cooling record keeps its water type. In total, the 501 plants give 22.77~\bgal of offsite water: 17.54~\bgal of fresh surface water, 2.09~\bgal of fresh groundwater, 0.18~\bgal of fresh water from another source, 2.32~\bgal of reclaimed water, 0.42~\bgal of saline or brackish water, and 0.23~\bgal of other water (Figure~\ref{fig:app_plants}). When we break the offsite water down by technology, as in Figure~\ref{fig:flow}, we estimate the water of each technology at a plant with several technologies, such as a coal unit and a gas turbine, by its share of the plant's generation. Figure~\ref{fig:app_cdf} shows the carbon, water, and electricity attributed to data center facilities at each plant.

\textbf{Onsite water (Scope 1).} To estimate the onsite water of each data center facility, we use the data and methods of the 12 operators studied in~\cite{han2026smallbottle}, which cover 660 data center facilities. One hyperscaler reports the water consumption of each site~\cite{Google_SustainabilityReport_2025} (58 data center facilities), and another reports the withdrawal of each site~\cite{meta2025environmentaldata}, which we multiply by the ratio of consumption to withdrawal of its data centers in its report (76 data center facilities). For the other ten operators, we use their U.S.\ totals in Table~2 of~\cite{han2026smallbottle} (526 data center facilities). For a further operator, we apply its reported WUE of 0.996~L/kWh and PUE of 1.41~\cite{ironmountain2024} to the IT electricity of its 11 data center facilities, that is, their electricity divided by the PUE. For the other 780 data center facilities, we use the average WUE (0.57~L/kWh) of the 12 operators~\cite{han2026smallbottle}. For these reports, we follow the assumptions of~\cite{han2026smallbottle}, and split each site or company total over the data center facilities it covers that operated before 2024 by their IT energy.

The 13 operators account for 74.1\% of the electricity of our sample and 71.6\% of its onsite water. In total, the 1,451 data center facilities consume an estimated 15.17~\bgal of water onsite in 2024, or 0.45~L per kWh of facility electricity, which lies within the range of recent estimates: 0.38~L/kWh in LBNL's national estimate for 2023~\cite{shehabi2024us} and 1.40~L/kWh in the estimate of~\cite{Sustainability_AI_FengqiYou_Cornell_Nature_Sustainability_2025_xiao2025environmental} for AI data center facilities in 2024.

To study months, we then split the annual onsite water of each data center facility over the 12 months. Onsite water consumption is seasonal: data center facilities evaporate more water when outdoor temperatures are higher. This seasonality is especially pronounced for facilities that rely mainly on dry cooling with evaporative or adiabatic assistance, whose water consumption is concentrated in a small fraction of the hottest days of the year~\cite{han2026smallbottle}. However, operators report onsite water consumption only as annual totals in their sustainability reports, so we allocate each facility's annual onsite consumption to months using a simple rule. For a facility whose annual WUE is below 0.5~L/kWh, we assume that it uses evaporative or adiabatic cooling mainly in hot periods and spread its onsite water consumption over June--August in proportion to their hours~\cite{Water_DataCenterEnergy_Tradeoff_Arizona_Real_Measurement_WUE_Monthly_2022_KARIMI2022106194,han2026smallbottle}, so that each of these three months holds about four times the water of its average month (Figure~\ref{fig:months_b}). Otherwise, we assume that cooling water is used year-round and spread its onsite water consumption over all months in proportion to their hours.

In practice, the onsite water consumption of some hyperscale data centers is even more concentrated~\cite{han2026smallbottle}. For example, one hyperscale operator reports that water-based cooling at its data centers in Northern Virginia ran only 3.3\% of the year in 2025, on the hottest days~\cite{Water_Amazon_Cooling_3point3Percent_Weissman_Closed_Loop_Cooling_2026}. Water used in so few hours implies an hourly peak-to-average ratio of about 30, and likely a monthly ratio above 4 if these hours fall mostly within one or two months.

\section{Source and Downstream Subwatersheds}\label{app:network}

\subsection{Where the Water Is Taken}\label{app:sources}

\textbf{Where the water is taken.} To compare the water of data center facilities with local water use and to follow it downstream, we place each gallon at the point where it is taken, and the one HUC12 that contains this point is its source HUC12. The water sources of power plants are documented in many different records, such as EIA filings, discharge permits, nuclear licensing documents, and state water rights and well records. We search these records for each plant, and for the sources that are difficult to verify or that we do not find in them, we assume that the water is taken at the plant. For the surface water of a plant, the point is its documented intake, or a point on its documented cooling-water body, such as the lake or the canal that supplies it. For two plants with several documented sources, we split the water among them by their monthly shares. For three plants in California that use State Water Project water delivered by the California Aqueduct, we assume that the water is taken from the Sacramento River at Walnut Grove, where Delta channels carry river water toward the project's pumps. These three plants account for 76.6~Mgal, only 0.3\% of the offsite water, which shows that this assumption is reasonable. Where records place the intake in the plant's own HUC12, we use the plant's location. We place groundwater at documented wells, or at the plant when its wells are not known, and the other water classes at the plant. Of the 22.77~\bgal of offsite water, 6.09~\bgal lies at documented intakes and wells, 4.10~\bgal at points on documented cooling-water bodies, 12.53~\bgal at the plants, including the 2.96~\bgal of reclaimed, saline or brackish, and other water, and 0.05~\bgal at intakes that remain uncertain. Overall, 95\% of the offsite fresh water, including 99.7\% of its fresh surface water, is located from documented records.

For onsite water, we use the HUC12 that contains the data center facility. USGS allocates public-supply consumption to the subwatersheds of the water service areas where customers are located~\cite{usgs_ps_reanalysis}, and our placement is consistent with this allocation and with the public-supply consumption in our reference, as the actual sources of the utilities that serve data center facilities are difficult to verify. The 1,451 data center facilities lie in 516 HUC12s. For the 13 operators~\cite{han2026smallbottle,ironmountain2024}, the water type follows their reports~\cite{han2026smallbottle}: three operators report part of their water as groundwater (0.2--5.5\%), one reports recycled and other alternative water (12.8\%), and two report reclaimed water for named sites. We treat all other onsite water, including the water from municipal supply, as fresh surface water, as surface water accounts for most of the water consumption of data center facilities~\cite{han2026smallbottle,Water_US_Public_WaterAnalysis_USGS_Report_2025_Medalie2025}. The one exception is a data center facility in McCamey, Texas, a dry area where the subwatershed below it carries very little streamflow and the town's public water system draws only groundwater~\cite{epa_sdwis,twdb2026upton}. Counted as surface water, its water would exceed this streamflow in 52 of the 132 months from October 2009 to September 2020, so we count it as groundwater. This rule sets only the type and location of the 14.51~\bgal of onsite fresh surface water, 42\% of the fresh water of data center facilities, and not its volume (Appendix~\ref{app:water}).

A source is a HUC12 where data center facilities consume fresh water. The 34.51~\bgal of fresh water lies in 857 source HUC12s: 516 hold onsite water and 365 offsite water, 24 of them both. The other 3.43~\bgal is reclaimed, saline or brackish, or other water. It lies in 97 HUC12s, 74 of which hold no fresh water for data center facilities and are therefore not sources. Comparisons at the sources include all fresh water, and only fresh surface water is routed downstream.

\subsection{Downstream Subwatersheds}\label{app:downstream}

\textbf{Downstream HUC12s.} To find the HUC12s whose streamflow the water of data center facilities reduces, we follow the downstream links of the WBD (October 2020) with the five corrections of the NWAA~\cite{usgs_wbd,usgs_iwaa2025}, in which each HUC12 drains into one downstream HUC12. The downstream HUC12s of a source are all HUC12s on its flow path below it, to the end of the network. We count as downstream HUC12s only those that are not sources themselves: the 762 sources of fresh surface water lie upstream of 4,184 HUC12s, and the 3,849 of them without fresh water for data center facilities are the downstream HUC12s. For each downstream HUC12 $k$ and month $m$, the water missing from its streamflow because of data center facilities is the fresh surface water that they consume at all sources upstream of it, $\sum_{i \in \mathcal{U}(k)} W_0(i,m)$.

\textbf{Streamflow.} To measure how much the water of data center facilities reduces the streamflow downstream, we use the monthly streamflow $Q(k,m)$ of the USGS water budget (variable \texttt{q\_ws\_cum\_m3})~\cite{miller2024waterbudget}, the water that HUC12 $k$ and all HUC12s upstream of it generate in month $m$ before any consumption. The USGS water budget that we use gives this streamflow from October 2009 to September 2020.
Thus, we cannot compare the data center water consumption of 2024 with the streamflow that actually occurred in 2024. Instead, we use each of these 11 years as a reference scenario for the streamflow of 2024: we compare the surface water consumed for data centers in each month of 2024 with the streamflow of the same calendar month in each year. Because these years range from wet to dry, the results show how the same consumption would weigh on downstream streamflow under different hydrological conditions. This perspective is particularly relevant because extreme weather is becoming more frequent~\cite{ipcc2021spm, Google_Heatwave_Cooling_DataCenter_ISCA_2026_patel2026prometheus}, which may bring more droughts and water shortages.
The mean over the Augusts in Table~\ref{tab:overview} averages the counts of the 11 Augusts. Of the 3,849 downstream HUC12s, we leave out 12 units of Great Lakes open water and shoreline, whose streamflow does not represent the lake, and 4 units around the Santee Cooper Project in South Carolina, where most of the outflow of Lake Marion is diverted to Lake Moultrie, from which water flows to the Cooper River and, through the Rediversion Canal, back to the Santee River~\cite{scdes2025santee}, transfers that the USGS streamflow does not represent. Of the other 3,833, 37 have no USGS streamflow record and 2 have no streamflow in any month, and the remaining 3,794 enter the comparison. As in the USGS water budget, which counts consumption where the water is consumed~\cite{miller2024waterbudget}, $s(k,m)$ indicates the pressure of data center water consumption on the streamflow of each HUC12.

\textbf{Residents.} To show how many people live where data center water consumption is taken and where it reduces the streamflow, we count the residents of each HUC12 from the 2020 Census blocks~\cite{census2020}, the latest year with block-level counts. We count source and downstream HUC12s separately, so the downstream residents do not include the residents of any source: a HUC12 that is a source counts only as a source, even if it also lies below another source. About 66.2 million people live in the 857 source HUC12s, and another 42.2 million in the 3,849 downstream HUC12s. For a single source, its downstream residents are the people in the HUC12s on its flow path below it.

\end{document}